\documentclass[journal]{IEEEtran}
\usepackage{amsmath,amssymb,amsthm,mathtools}
\usepackage{booktabs,array,multirow,graphicx,microtype}
\usepackage[flushleft]{threeparttable}
\usepackage{algorithm,algpseudocode}
\usepackage{xcolor}
\usepackage[hidelinks]{hyperref}
\usepackage{balance}
\usepackage{tikz}
\newcommand{\orcid}[1]{\href{https://orcid.org/#1}{\raisebox{-0.25ex}{\begin{tikzpicture}[baseline=-0.5ex]\fill[green!55!black] (0,0) circle (0.9ex);\node[white,font=\bfseries\fontsize{4.5}{4.5}\selectfont] at (0,0) {iD};\end{tikzpicture}}}}

\newcommand{\R}{\mathbb{R}}
\newcommand{\norm}[1]{\lVert #1\rVert}
\newcommand{\abs}[1]{\lvert #1\rvert}
\newcommand{\ip}[2]{\langle #1,#2\rangle}
\DeclareMathOperator*{\argmax}{arg\,max}
\DeclareMathOperator*{\argmin}{arg\,min}
\DeclareMathOperator{\diag}{diag}
\newcommand{\Mset}{\mathcal{M}}
\newcommand{\Ps}{\mathcal{P}_{\mathrm{s}}}
\newcommand{\Ph}{\mathcal{P}_{\mathrm{h}}}
\newcommand{\Bset}[2]{\mathcal{B}_{#1}(#2)}
\newcommand{\neff}{n_{\mathrm{eff}}}
\newcommand{\Lrho}{L_{\rho}}
\newcommand{\1}{\mathbf{1}}
\theoremstyle{plain}
\newtheorem{theorem}{Theorem}
\newtheorem{lemma}{Lemma}
\newtheorem{proposition}{Proposition}
\newtheorem{corollary}{Corollary}
\theoremstyle{definition}
\newtheorem{assumption}{Assumption}

\begin{document}
\title{One-Pass Certified and Adaptive Network Intrusion Detection under Cost-Weighted Threat Models}
\author{Md Mehedi Hasan\,\orcid{0000-0002-2081-6125}, Rafiqul Islam\,\orcid{0000-0001-8317-5727}, Quazi Mamun\,\orcid{0000-0003-2196-7651}, and Md Zahidul Islam\,\orcid{0000-0002-4868-4945}\\
\normalsize\itshape Connectivity Innovation Network and School of Computing, Mathematics and Engineering, Charles Sturt University, Australia\\
\normalsize\upshape Corresponding author: Md Mehedi Hasan (mhasan@csu.edu.au)}
\maketitle

\begin{abstract}
Deep-learning intrusion detectors can be evaded by perturbed flows, degrade as traffic and attack families drift, and must run on edge gateways with little compute. Few detectors address all three problems with a guarantee that can be checked for each decision. This paper presents a one-pass certified and adaptive detector under a cost-weighted threat model. Each flow feature has a mobility cost: free features cost one unit, soft-protected features cost a multiple $\rho$, and hard-protected features, such as the destination port, cannot be moved. The detector is a Bj\"orck-orthonormalized network with sorting activations, trained with a margin term. Its certified radius is computed in closed form from one forward pass, without sampling. Only the final layer adapts online, within a bounded ball, so the radius is recomputed in closed form after each update. We prove that the certificate is sound and monotone in $\rho$, quantify its looseness, bound the certified training error, and give regret and stability guarantees. On CIC-IDS2017, UNSW-NB15, and Edge-IIoTset, the model certifies 87.3\%, 95.4\%, and 95.2\% of test flows at budget $\varepsilon=2$, with no violation in 43,943 audited tests. A certified decision takes 0.11\,ms on a Raspberry Pi 5. The certificate is within 0 to 3.7 points of randomized smoothing, which needs 100 to 300 forward passes. The cost-weighted threat model adds 27 to 41 points of certified accuracy over an all-features-free model. At $\varepsilon=4$ the certificate lags smoothing, and F1 is 1 to 4 points below adversarial training. Head-only adaptation recovers new attack families but erodes the certificate unless a margin-aware update is used, which costs recall.
\end{abstract}


% =====================================================================
\section{Introduction}\label{sec:intro}
\IEEEPARstart{N}{etwork} intrusion detection systems (NIDS) based on deep learning now reach high accuracy on public benchmarks. The community has therefore moved to three harder questions. First, can an attacker who knows or can probe the detector evade it? Second, does the detector stay accurate when traffic and attack families change after deployment? Third, is it cheap enough to run where the traffic is, at the gateway or on the edge device \cite{ferrag2022,keskin2026,wijethilaka2025}? Each question has a literature of its own. The first question has produced many attacks that craft evasive flows against learned detectors \cite{wang2024progen,gong2026,zhang2025expl,mao2025transfer,liu2025team} and many defenses that harden the detector or filter its inputs \cite{paya2024,he2024,hu2025,chen2026sage,awad2025}. The second has produced drift-aware and self-adaptive detectors \cite{yang2025drift,shyaa2026,rullo2024,zha2025}, and the third lightweight models for edge gateways \cite{saleem2026,deng2026,jeribi2026,ali2025}. What is largely missing is a detector that addresses all three questions \emph{with a guarantee}. Such a guarantee should state, for every individual decision, how large a perturbation of the flow cannot change the verdict. It should survive online updates of the model. It should also be computed fast enough for use at line rate.

Empirical robustness is established only by the attacks that the evaluator happened to try, so it bounds true robustness from above. A defense that looks strong against the attack used to build it can be fragile to a different one. Robustness that generalizes across attacks is therefore a stated goal of recent work \cite{daga2026,he2024}. A certificate inverts the burden of proof: for a given flow the detector returns a radius, and no perturbation inside the radius, whatever the attacker's algorithm, changes the decision. Certified robustness is now a mature topic for images and other continuous inputs. It includes smoothing-based \cite{fang2025,zhong2025,lin2025} and Lipschitz-related \cite{avant2024,zhao2026} approaches, as well as regularizers that raise the certified radius \cite{li2024boost}. However, these guarantees are formulated for isotropic balls, in which every input coordinate is equally easy to move. Network flows are not of that kind. A flow record mixes three kinds of quantities. Some are cheap for an attacker to control, such as packet sizes, inter-arrival times, and payload volume. Others are expensive to alter because they change the traffic's function or the attack's effect. The rest cannot be altered at all without changing the destination service, such as the destination port. Problem-space analyses of attacks against NIDS make exactly this point. A perturbation in feature space is a threat only if it can be realized as traffic. Which features can be moved, by how much, and at what cost therefore determines how strong an attacker is \cite{alhussien2024,hasan2026,kumar2025}. A certificate that ignores this structure has two failure modes. It may protect the detector against adversaries that cannot exist, which costs accuracy and certified radius. Or it may be restricted to a binary split into free and frozen features, which is too coarse to separate a packet-size field from a protocol field.

Certification is also only half of the deployment problem, because an intrusion detector lives in a non-stationary world. New attack families appear and the benign distribution drifts, so the detector has to be updated as labeled data arrive \cite{yang2025drift,shyaa2026,zhang2026open,korycki2023}. Updating a model changes its decision boundary, and with it every certificate that has been issued. A detector whose guarantee is valid only for the weights frozen at training time offers little to an operator who retrains weekly. Conversely, the adaptive detectors in the literature \cite{ganguly2024,babayomi2026,rullo2024} are evaluated empirically, without a statement about what an update does to robustness. Whether adaptation and certification can be combined, and at what price in recall and certified accuracy, is the question that this paper answers.

\begin{figure*}[!t]
\centering
\includegraphics[width=\textwidth]{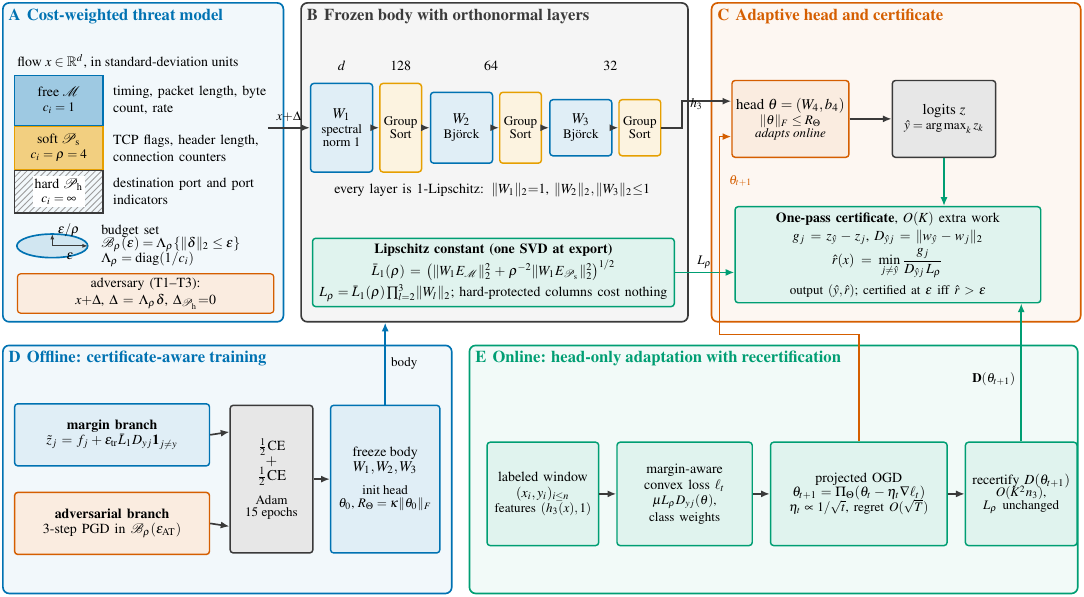}
\caption{Architecture of the proposed certified and adaptive detector. (A)~Cost-weighted threat model: free, soft-protected and hard-protected features have costs $1$, $\rho$ and $\infty$, and the adversary moves a flow inside the ellipsoidal budget set $\Bset{\rho}{\varepsilon}$. (B)~Frozen body with a spectrally normalized first layer and two Bj\"orck-orthonormalized GroupSort layers, which together fix the Lipschitz constant $\Lrho$. (C)~Adaptive head $\theta=(W_4,b_4)$ confined to a Frobenius ball; the logits and the pairwise head distances give the one-pass certified radius. (D)~Offline training with a margin branch and a three-step adversarial branch. (E)~Online adaptation by projected online gradient descent with a margin-aware loss, followed by closed-form recertification.}
\label{fig:arch}
\end{figure*}

We study a detector built from a Bj\"orck-orthonormalized \cite{bjorck1971} network with a sorting activation. The network is trained with a margin term so that the certificate is accurate at the budgets of interest. It is certified in a \emph{cost-weighted} threat model, in which each feature has a mobility cost. Free features cost one unit per standard deviation, and soft-protected features cost a multiple $\rho$. Hard-protected features, such as the destination port, have infinite cost and are never moved (Section~\ref{sec:threat}). The certified radius is computed in closed form from one forward pass and the pairwise distances between the rows of the last layer; no sampling is needed. Adaptation changes only the last layer, within a bounded ball around the trained head. The radius of every flow can therefore be recomputed after each update from the new head alone. The update also has a regret bound that holds for any sequence of windows, including one chosen by an adversary who sees the current head (Sections~\ref{sec:method} and~\ref{sec:theory}). Figure~\ref{fig:arch} gives the overview: a frozen body carries the Lipschitz structure, and a small head adapts, which makes both the certificate and the adaptation cheap. The detector is split into a frozen body that carries the Lipschitz structure and a small head that moves, which makes both the certificate and the adaptation cheap.

The paper makes four contributions. (i)~A \emph{cost-weighted threat model} for flows, whose budget set propagates through an affine layer in closed form, with a radius that is monotone in $\rho$. (ii)~A \emph{one-pass certificate} with a proof of soundness. We factorize its looseness into three factors, with exactness in an affine region. We also bound the certified training error by the margin loss and give a finite-sample confidence bound on certified accuracy \cite{hoeffding1963}. (iii)~\emph{Certificate-aware training and adaptation}. The hybrid objective combines a margin-augmented loss with a short adversarial branch. The head-only online update uses a margin-aware loss and closed-form recertification. For this update we prove regret, stability, and tracking bounds. (iv)~An \emph{evaluation designed to find where the claims fail}. It uses three benchmarks, a soundness audit with a positive control, and seven attacks, including black-box and targeted ones. It also includes a randomized-smoothing baseline at matched inference budgets, ablations of every component, drift streams with an adaptive adversary, and measurements on a Raspberry Pi~5.

The certificate is sound in every audit, with no counterexample in the 43,943 audited tests of the three final models. It is also useful at moderate budgets. At $\varepsilon=2$ it certifies 0.873, 0.954 and 0.952 of the test flows of CIC-IDS2017, UNSW-NB15 and Edge-IIoTset, in 0.11\,ms per flow on a Raspberry Pi~5. It is within 0 to 3.7 points of randomized smoothing at that budget and needs one forward pass instead of 100 to 300. The cost-weighted threat model, not the architecture alone, accounts for most of the gain over an all-features-free certificate (27 to 41 points of certified accuracy at $\varepsilon=2$ in the study that isolates it). We also report where the method falls short. At $\varepsilon=4$ the certificate is far behind both smoothing and the empirical robustness of the same model. The F1 of the certified model is a few points below adversarial training and TRADES. Head-only adaptation recovers new families quickly but erodes the certificate unless a margin-aware update is used, and that update gives up recall. On UNSW-NB15 no setting recovers both. Sections~\ref{sec:related}--\ref{sec:theory} cover related work, the threat model, the method, and the theory. Sections~\ref{sec:setup}--\ref{sec:conclusion} give the protocol, results, limitations, and conclusion.

% =====================================================================
\section{Related Work}\label{sec:related}
\subsection{Attacks on and defenses of learned intrusion detectors}
Attacks on NIDS differ from attacks on images in what counts as a valid perturbation. Alhussien et al.\ add constraints that keep the perturbed flow plausible and analyze transferability \cite{alhussien2024}. Kumar et al.\ use functionality-preserving adversarial examples and detect them with autoencoders \cite{kumar2025}. Hasan et al.\ study the gap between the vulnerabilities shown on benchmarks and the constraints that hold in practice \cite{hasan2026}. Our cost-weighted budget set operationalizes this observation. Generation strategies include projection-based generation \cite{wang2024progen}, type-specific universal perturbations \cite{gong2026}, temporal attacks against recurrent detectors \cite{liu2025team}, and explainable and transferable attacks \cite{zhang2025expl,mao2025transfer}. Black-box probing with adaptive queries \cite{ennaji2025} and cheap noise probes \cite{daga2026} exposes fragility without model knowledge. Most defenses are empirical. Adversarial training remains the standard technique and can be analyzed as robust optimization \cite{shaham2018}. Recent refinements use adaptive smoothing \cite{li2025robust} and a feature-similarity objective for targeted attacks \cite{xu2026}. Other work aims at robustness that generalizes across attacks \cite{he2024}, detects adversarial inputs or adds a second stage \cite{hu2025,chen2026sage,paya2024,awad2025}, or preserves robustness through transfer learning \cite{huang2025card}. None of these gives a guarantee: their robustness is reported against the attacks the authors tried, which is the limitation that certification removes. We use PGD-based adversarial training and TRADES as the strongest empirical comparisons.

\subsection{Certified robustness and Lipschitz networks}
Two families of certificates dominate. \emph{Smoothing-based} certificates convert a base classifier into a smoothed one and bound the radius by the top-class probability under noise. Recent work uses ensembles of heads \cite{fang2025}, split Lipschitz randomized smoothing \cite{zhong2025}, and adversarially trained self-explaining smoothed classifiers \cite{lin2025}. The price is inference cost, since a certificate needs many forward passes and its guarantee is probabilistic. \emph{Lipschitz-based} certificates bound the radius from the margin and a global Lipschitz constant and cost one forward pass; their quality depends on how tight the constant is. Analytical bounds on local Lipschitz constants of ReLU networks \cite{avant2024}, H\"older networks \cite{zhao2026} and similarity regularization \cite{li2024boost} address this tightness. Orthogonal layers keep the constant of each layer at one by construction, and the iteration of Bj\"orck and Bowie is the routine we use to orthonormalize hidden layers \cite{bjorck1971}. Our certificate is of the second kind and differs in three respects. First, the budget set is cost-weighted rather than isotropic. Second, the training objective is derived so that the margin-augmented loss is a surrogate for the certified error. Third, the head that determines the radius can be updated online with closed-form recertification. We did not find certified robustness for tabular flow records with feature-specific mobility in the literature we searched. A statistical complement is a finite-sample confidence bound for certified accuracy, for which we use Hoeffding's inequality \cite{hoeffding1963}.

\subsection{Concept drift, online learning and edge deployment}
Existing approaches adapt the detector with self-supervised objectives \cite{yang2025drift}, transfer learning with dynamic mode switching \cite{shyaa2026}, online ensembles with uncertainty-aware thresholds for industrial IoT \cite{babayomi2026}, and detection of non-stationarity in federated online learning \cite{ganguly2024}. Clustering and generative augmentation \cite{zha2025}, known/unknown attack detection \cite{zhang2026open}, and context-aware self-adaptive systems \cite{rullo2024} address related settings. Adversarial concept drift detection studies poisoning on a data stream \cite{korycki2023}. To our knowledge none of these states what adaptation does to a robustness guarantee. Edge deployment imposes memory, latency, and energy limits. Resource-constrained detectors range from low-cost systems on a Raspberry Pi \cite{wijethilaka2025} and reliability-aware flow classifiers \cite{keskin2026} to hierarchical gateway detectors robust to corrupted inputs \cite{jeribi2026}. Other work uses quantized models \cite{deng2026}, transfer learning at the edge \cite{ali2025}, and federated or few-shot detectors \cite{saleem2026}. Our contribution is orthogonal. We measure what a certified decision and a recertified adaptation round cost on this hardware class. We use public benchmarks \cite{ferrag2022,sharafaldin2018,moustafa2015} and treat them as benchmarks, not as production traffic.

In summary, the attack literature defines what a realistic adversary can do but offers no guarantee. The defense literature hardens detectors without one. The certified-robustness literature offers guarantees for isotropic balls and static models. The drift literature adapts detectors without a statement about robustness. The proposed method sits at the intersection, and we state where it is not better than the best empirical defenses or smoothing.

% =====================================================================
\section{Threat Model}\label{sec:threat}
A flow is a vector of protocol-bound summary statistics, so the usual unconstrained $\ell_p$ ball is neither realistic nor informative. Some features are free to move. Some can be moved only by expensive protocol-level manipulation. Some cannot be moved without destroying the flow's meaning. This section formalizes that asymmetry as a \emph{cost-weighted} budget set and fixes the adversary and the robustness measures.

\subsection{Flow representation, feature partition and budget set}\label{sec:threat:partition}
A flow is $x\in\R^{d}$ with label $y\in\{1,\dots,K\}$. Raw features are standardized with training statistics and clipped to $[-10,10]$, so a unit of distortion is one training standard deviation; the port indicators are left unstandardized. The classifier is $f(x)=W_Lh_{L-1}(x)+b_L\in\R^{K}$ with $h_0=x$, $h_l=\sigma(W_lh_{l-1}+b_l)$ and $\sigma$ non-expansive in $\ell_2$ (ReLU and GroupSort-2 both are, the latter by the rearrangement inequality). Write $w_k^\top$ for row $k$ of $W_L$ and
\begin{equation}\label{eq:margin}
g_j(x)=f_y(x)-f_j(x)=(w_y-w_j)^{\top}h_{L-1}(x)+(b_y-b_j),\quad j\neq y,
\end{equation}
so that $\argmax_kf_k(x)=y$ iff $\min_{j\neq y}g_j(x)>0$. The index set is partitioned as $[d]=\Mset\sqcup\Ps\sqcup\Ph$. \emph{Free} features $\Mset$ (timing, packet-length, byte-count and rate statistics) can be moved by pacing, padding or fragmenting traffic. \emph{Soft-protected} features $\Ps$ (TCP flag counts, header lengths, initial window sizes, sub-flow counts, connection-tracking counters) derive from protocol state and can be altered only by crafting packets. \emph{Hard-protected} features $\Ph$ (the destination port and its indicator features) identify the targeted service, and changing them changes the attack rather than disguising it. Each feature gets a cost $c_i=1$ on $\Mset$, $c_i=\rho\ge1$ on $\Ps$ and $c_i=+\infty$ on $\Ph$; with $m_i=1/c_i$ let $\Lambda_\rho=\diag(m)$. All experiments use $\rho=4$. Table~\ref{tab:data} gives the partition for the three datasets.

\begin{table}[!t]
\centering
\caption{Datasets and Feature Partition}
\label{tab:data}
\begin{threeparttable}
\footnotesize
\setlength{\tabcolsep}{3.3pt}
\begin{tabular}{@{}lrrrrrr@{}}
\toprule
Dataset & $K$ & $d$ & $|\Mset|$ & $|\Ps|$ & $|\Ph|$ & $\sqrt{\neff}$ \\
\midrule
CIC-IDS2017 \cite{sharafaldin2018} & 15 & 97 & 53 & 23 & 21 & 20.5 \\
UNSW-NB15 \cite{moustafa2015} & 10 & 60 & 25 & 14 & 21 & 15.8 \\
Edge-IIoTset \cite{ferrag2022} & 14 & 98 & 54 & 23 & 21 & 20.5 \\
\bottomrule
\end{tabular}
\begin{tablenotes}
\footnotesize
\item[] \textit{Note:} $K$ is the number of classes and $d$ the input dimension, including the 20 most frequent port indicators and the raw destination port (the 21 hard-protected columns). $\neff(\rho)=|\Mset|+\rho^2|\Ps|$ at $\rho=4$. The split is stratified 80/20; evaluation uses at most $10^5$ test flows.
\end{tablenotes}
\end{threeparttable}
\end{table}

Let $V=\{\Delta:\Delta_i=0\ \forall i\in\Ph\}$. For $\Delta\in V$ let $\norm{\Delta}_\rho=(\sum_{\Mset}\Delta_i^2+\rho^2\sum_{\Ps}\Delta_i^2)^{1/2}$, and $+\infty$ off $V$. The budget set is $\Bset{\rho}{\varepsilon}=\{\Delta:\norm{\Delta}_\rho\le\varepsilon\}$, and the adversary submits $x+\Delta$ with $\Delta\in\Bset{\rho}{\varepsilon}$. The scalar $\varepsilon$ is a total \emph{effort}. Moving a soft-protected feature by one standard deviation costs as much as moving a free feature by $\rho=4$ deviations. A hard-protected feature cannot be moved at any price.

\begin{proposition}[Structure of the budget set]\label{prop:ball}
(a)~$\Bset{\rho}{\varepsilon}=\Lambda_\rho\{\delta:\norm{\delta}_2\le\varepsilon\}$ is a compact convex ellipsoid in $V$ with semi-axes $\varepsilon$ on $\Mset$ and $\varepsilon/\rho$ on $\Ps$. (b)~For $1\le\rho\le\rho'$, $\Bset{\infty}{\varepsilon}\subseteq\Bset{\rho'}{\varepsilon}\subseteq\Bset{\rho}{\varepsilon}\subseteq\Bset{1}{\varepsilon}$, where $\Bset{1}{\varepsilon}$ is the Euclidean ball in $V$ and $\Bset{\infty}{\varepsilon}$ is the binary free/protected model. (c)~$\Bset{1}{\varepsilon/\rho}\subseteq\Bset{\rho}{\varepsilon}$. (d)~$\{\norm{\Delta}_\infty\le\varepsilon/\sqrt{\neff(\rho)}\}\cap V\subseteq\Bset{\rho}{\varepsilon}$.
\end{proposition}
\begin{proof}[Proof sketch]
(a) is the image of a Euclidean ball under a diagonal map; (b) and (c) follow because the coefficients of $\norm{\cdot}_\rho^2$ are non-decreasing in $\rho$ and $\norm{\Delta}_\rho\le\rho\norm{\Delta}_2$; (d) from $\norm{\Delta}_\rho^2\le\neff\norm{\Delta}_\infty^2$.
\end{proof}
Robustness under $\Bset{\rho}{\varepsilon}$ therefore implies robustness under the binary model at the same $\varepsilon$, and the true robust radius $R_\rho(x,y)$ satisfies $R_1\le R_\rho\le\rho R_1$ and $R_\rho\le R_{\rho'}\le R_\infty$ for $\rho\le\rho'$. The dual geometry is explicit. For $a\in\R^d$, $\sup_{\Delta\in\Bset{\rho}{\varepsilon}}a^\top\Delta=\varepsilon\norm{\Lambda_\rho a}_2$ (Cauchy--Schwarz). The steepest-ascent direction is therefore $\Lambda_\rho^2\nabla_x\ell$. Gradients on soft-protected features are damped by $\rho^{-2}$, and those on hard-protected features are removed. All attacks are run in the coordinates $\delta$ with Euclidean projection onto $\{\norm{\delta}_2\le\varepsilon\}$ and applied as $x+\Lambda_\rho\delta$, which is exact projected gradient ascent on $\Bset{\rho}{\varepsilon}$. We choose Euclidean geometry because orthonormal and spectrally constrained networks give closed-form $\ell_2$ certificates \cite{tsuzuku2018,anil2019}; an $\ell_\infty$ statement follows from (d) ($\neff=421,249,422$ for the three datasets at $\rho=4$). We do not intersect the set with the box or with integrality constraints, so attacks and certificates cover a superset of physically realizable perturbations.

\subsection{Propagation of the budget through the network}\label{sec:threat:prop}
The budget enters the certificate only through the Lipschitz constant of $h_{L-1}$ measured from $\norm{\cdot}_\rho$ to $\norm{\cdot}_2$. Let $E_{\mathcal S}$ select the columns of an index set $\mathcal S$.
\begin{lemma}[First layer under the cost-weighted metric]\label{lem:first}
Let $L_1(\rho)=\norm{W_1\Lambda_\rho}_2$ and $\bar L_1(\rho)=(\norm{W_1E_{\Mset}}_2^2+\rho^{-2}\norm{W_1E_{\Ps}}_2^2)^{1/2}$. Then $\norm{W_1\Delta}_2\le L_1(\rho)\norm{\Delta}_\rho$ on $V$ with a constant that cannot be improved; $L_1\le\bar L_1\le\sqrt2L_1$; and $\norm{W_1E_{\Mset}}_2\le L_1(\rho)\le\norm{W_1}_2$, with $L_1$ non-increasing in $\rho$ and tending to $\norm{W_1E_{\Mset}}_2$.
\end{lemma}
\begin{proof}[Proof sketch]
Write $\Delta=\Lambda_\rho\delta$ with $\norm{\delta}_2=\norm{\Delta}_\rho$. Since $\Lambda_\rho$ has disjoint supports, $(W_1\Lambda_\rho)(W_1\Lambda_\rho)^\top=A+\rho^{-2}B$ with $A,B\succeq0$ the Gram matrices of the two column blocks; then $\max\{\lambda_{\max}(A),\rho^{-2}\lambda_{\max}(B)\}\le\lambda_{\max}(A+\rho^{-2}B)\le\lambda_{\max}(A)+\rho^{-2}\lambda_{\max}(B)$ by Weyl's inequality.
\end{proof}
Combining the lemma with the non-expansive activations and the spectral norms of the later layers gives, for every $x$ and $\Delta\in V$,
\begin{equation}\label{eq:prop}
\norm{h_{L-1}(x+\Delta)-h_{L-1}(x)}_2\le\Lrho\norm{\Delta}_\rho,\qquad \Lrho=\bar L_1(\rho)\prod_{l=2}^{L-1}\norm{W_l}_2,
\end{equation}
where we use the block constant $\bar L_1$, which needs two spectral norms of column blocks and is at most $\sqrt2$ times the exact constant. The right side of~\eqref{eq:prop} depends on the body only, and the head enters through the margins~\eqref{eq:margin}, which is why adapting the head leaves $\Lrho$ unchanged.

\subsection{Adversary, drift and robustness measures}\label{sec:threat:adv}
The adversary is untargeted: given $(x,y)$ it seeks $\Delta\in\Bset{\rho}{\varepsilon}$ with $\min_{j\neq y}g_j(x+\Delta)\le0$, applied independently to each flow, to malicious flows (evasion) or benign ones (alert flooding). We consider three tiers. T1 is a static white-box adversary who knows the weights and the deployed head (PGD with margin objective and restarts \cite{madry2018}, APGD-CE, APGD-DLR, and targeted APGD-T \cite{croce2020}). T1, a static white-box adversary who knows the weights and the deployed head (PGD with margin objective and restarts \cite{madry2018}, APGD-CE, APGD-DLR and targeted APGD-T \cite{croce2020}); T2 is an adaptive adversary who additionally observes the current head $\theta_t$ in each adaptation round and best-responds on each window. T3 is a query-only adversary (NES \cite{ilyas2018}, random search, transfer from surrogates). A T3 attack that beats T1 signals gradient masking, so T3 is a diagnostic and not the threat we certify against (Table~\ref{tab:tiers}). 
\begin{table}[!t]
\centering
\caption{Adversary Tiers}
\label{tab:tiers}
\begin{threeparttable}
\footnotesize
\begin{tabular}{@{}p{0.2\columnwidth}p{0.32\columnwidth}p{0.4\columnwidth}@{}}
\toprule
Tier & Knowledge & Attacks used \\
\midrule
T1 static white-box & body and deployed head $\theta_0$, constants & PGD with restarts \cite{madry2018}; APGD-CE/DLR/T \cite{croce2020} \\
T2 adaptive & T1 plus current head $\theta_t$ and update rule & multi-step PGD best response to $\theta_t$ on each window \\
T3 query-only & output scores or a surrogate & NES \cite{ilyas2018}, random search, transfer \\
\bottomrule
\end{tabular}
\begin{tablenotes}
\footnotesize
\item[] \textit{Note:} All attackers act inside $\Bset{4}{\varepsilon}$ as $\Delta=\Lambda_\rho\delta$, $\norm{\delta}_2\le\varepsilon$.
\end{tablenotes}
\end{threeparttable}
\end{table}

Beyond evasion, the stream may contain (D1) novel attack families absent from training, or (D2) a bounded covariate shift. Neither lies in $\Bset{\rho}{\varepsilon}$, and both are addressed by head adaptation $\theta_{t+1}=\Pi_\Theta(\theta_t-\eta_t\nabla\ell_t(\theta_t))$ in rounds $t=1,\dots,T$ after the labels of each window are revealed.

Consider a test set $\mathcal D$ and an attack $\mathcal A$ that returns $\Delta_{\mathcal A}\in\Bset{\rho}{\varepsilon}$. Let $\mathrm{Acc}$ be the clean accuracy. Let $\mathrm{AA}_{\mathcal A}(\varepsilon)$ be the fraction correct both clean and under $\mathcal A$. Let $\mathrm{RA}(\varepsilon)$ be the fraction correct at every point of the set. Let $\mathrm{CA}(\varepsilon)=\mathbb E_{\mathcal D}\1\{r_\rho(x)>\varepsilon\}$ be the certified accuracy, with $r_\rho$ the radius of Proposition~\ref{prop:cert} below (zero if misclassified). The empirical radius $\hat R_{\mathcal A}(x,y)$ is the smallest budget on a bisection grid at which $\mathcal A$ succeeds, and the tightness ratio is $\kappa_{\mathcal A}=\hat R_{\mathcal A}/r_\rho$.
\begin{proposition}[Soundness chain]\label{prop:chain}
For every attack and every $\varepsilon>0$, $\mathrm{CA}(\varepsilon)\le\mathrm{RA}(\varepsilon)\le\mathrm{AA}_{\mathcal A}(\varepsilon)\le\mathrm{Acc}$, and pointwise $r_\rho\le R_\rho\le\hat R_{\mathcal A}$, so $\kappa_{\mathcal A}\ge1$.
\end{proposition}
\begin{proof}[Proof sketch]
If $r_\rho(x)>\varepsilon$, the prediction is constant on the set (Proposition~\ref{prop:cert}). A flow robust on the set is correct at $0$ and at $\Delta_{\mathcal A}$. A counterexample at $\varepsilon'$ bounds $R_\rho\le\varepsilon'$ by nestedness.
\end{proof}
The chain is both a statement and a test: an attack that breaks the prediction at $0.99\,r_\rho(x)$ is a counterexample to the implementation or to the proof. The ratio $\kappa_{\mathcal A}$ over-states the true looseness $R_\rho/r_\rho$ because $\hat R_{\mathcal A}\ge R_\rho$.

\begin{assumption}[Containment]\label{ass:contain}
The effort a real adversary needs to realize a valid-flow perturbation $\Delta$, in the units of $\varepsilon$, is at least $\norm{\Delta}_\rho$, so every realizable perturbation at effort $\varepsilon$ lies in $\Bset{\rho}{\varepsilon}$.
\end{assumption}
This is a modeling assumption that we state and do not verify at packet level: a guarantee on flow features is not a guarantee on the underlying packet stream \cite{pierazzi2020}. It is conservative in one direction, since the set also contains perturbations that correspond to no valid flow. It is not conservative in the other direction, because couplings between a free and a protected feature are accounted for only through the choice of $\rho$. We also assume that labels revealed after each window are the true labels (honest feedback) and that the deployed classifier is deterministic and fully known to the T1/T2 adversary. Data poisoning, label manipulation, changes to hard-protected features, packet-level attacks and perturbations coordinated across flows are out of scope.

% =====================================================================
\section{Method}\label{sec:method}
The defense has two stages with different clocks. Offline, a small network is trained so that its certified radius under $\Bset{\rho}{\varepsilon}$ is large and its empirical robustness is high, and the \emph{body} is frozen. Online, only the output \emph{head} is adapted from labeled feedback and the certificate is recomputed in closed form after each update. Three requirements shape the design. Every hidden layer must be $1$-Lipschitz and as tight as possible (R1). The first-layer constant $\bar L_1(\rho)$ must be free to shrink on the columns the adversary controls (R2). The mutable state must be small and the adaptation objective convex (R3).

\subsection{Architecture}\label{sec:method:arch}
The network has $L=4$ layers with widths $(d,128,64,32)$, GroupSort-2 activations and a linear head $f(x)=W_4h_3(x)+b_4$, $W_4\in\R^{K\times32}$. It has 23,375, 18,474 and 23,470 parameters on the three datasets, of which the head holds $K(n_3+1)\in\{495,330,462\}$.

\emph{Hidden layers $l=2,3$} are orthonormalized by Bj\"orck iteration \cite{bjorck1971}: from a free matrix $V_l$ set $A_0=V_l/\norm{V_l}_2$ and
\begin{equation}\label{eq:bjorck}
A_{k+1}=\tfrac32A_k-\tfrac12A_kA_k^{\top}A_k,\qquad W_l=A_I,\quad I=20.
\end{equation}
The iteration acts on singular values through $\varphi(s)=\tfrac12(3s-s^3)$, is differentiated through by automatic differentiation, and was used with sorting activations in \cite{li2019,anil2019}.
\begin{lemma}[Bj\"orck map]\label{lem:bjorck}
For $a^{(0)}\in(0,1]$, $\varphi$ is increasing on $[0,1]$ with $\varphi(1)=1$, so $\norm{W_l}_2\le1$ for every iteration count $I$. With $e_k=1-a^{(k)}$, we have $e_{k+1}=\tfrac12e_k^2(3-e_k)$. Hence $e_k\le\tfrac23(3/4)^{2^k}$ once $a^{(0)}\ge\tfrac12$. Values below $\tfrac12$ reach $\tfrac12$ in at most $\lceil\ln(1/(2a^{(0)}))/\ln(11/8)\rceil$ steps.
\end{lemma}
The proof is elementary ($\varphi'(s)=\tfrac32(1-s^2)\ge0$ and $\varphi(s)\ge\tfrac{11}8s$ for $s\le\tfrac12$). The first claim makes the certificate safe. Whatever the state of the optimization, $\norm{W_l}_2\le1$. The certificate at export uses the exactly computed $\norm{W_l}_2$, so incomplete convergence can only loosen it. The rest shows it loosens little: $I=20$ iterations map every singular value of $V_l/\norm{V_l}_2$ above $8\times10^{-4}$ to within $10^{-3}$ of one. Because GroupSort-2 has a permutation Jacobian almost everywhere, the orthonormal layers neither attenuate nor amplify the margin gradient, so $\prod_{l\ge2}\norm{W_l}_2\approx1$ is attainable at no loss of expressiveness.

\emph{The first layer} is spectrally normalized but not orthonormal: $W_1=V_1/\norm{V_1}_2$ with one power-iteration step per update \cite{miyato2018}. This is forced by (R2). If $n_1\ge d$ and $W_1^\top W_1=I_d$, then $L_1(\rho)=\norm{\Lambda_\rho}_2=1$ for every $\rho$, so an isometric first layer is blind to the threat model. For $\norm{W_1}_2=1$, in contrast, the constant $L_1(\rho)\le\norm{W_1E_{\Mset\cup\Ps}}_2$ can fall below one when dominant singular directions load on hard-protected columns. The information in the 21 hard-protected columns enters $h_1$ at no cost to the certificate, and the optimizer exploits this.

\subsection{Certificate-aware hybrid training}\label{sec:method:train}
Let $D_{yj}=\norm{w_y-w_j}_2$. For a margin target $\varepsilon_{\mathrm{tr}}>0$ define the margin-augmented logits
\begin{equation}\label{eq:zadj}
\tilde z_j(x,y)=f_j(x)+\varepsilon_{\mathrm{tr}}\bar L_1(\rho)D_{yj}\1\{j\neq y\},
\end{equation}
which add to every wrong class the largest drop of the pairwise margin that a perturbation of size $\varepsilon_{\mathrm{tr}}$ can cause if all later layers are non-expansive.
\begin{proposition}[Surrogate]\label{prop:surrogate}
Let $P=\prod_{l\ge2}\norm{W_l}_2\le1$ and $\tilde r(x)=\min_{j\neq y}g_j/(D_{yj}\bar L_1)$. Then (i)~$\argmax_j\tilde z_j=y$ iff $\tilde r(x)>\varepsilon_{\mathrm{tr}}$; (ii)~$r_\rho=\tilde r/P\ge\tilde r$, so $\tilde r>\varepsilon_{\mathrm{tr}}$ certifies the flow at $\varepsilon_{\mathrm{tr}}$; (iii)~$\mathrm{CE}(\tilde z,y)\ge\ln2\cdot\1\{\tilde r\le\varepsilon_{\mathrm{tr}}\}$; (iv)~$\tilde r$ is invariant to the scale of the head.
\end{proposition}
(i) and (ii) follow from~\eqref{eq:zadj} and the definition of the radius; (iii) because $\tilde r\le\varepsilon_{\mathrm{tr}}$ puts some wrong class at least level with $y$, so $p_y\le\tfrac12$; (iv) because $g_j$ and $D_{yj}$ are both homogeneous of degree one in the head. The loss thus asks for exactly the property the certificate rewards, without constraining the head's scale, and $P\le1$ ensures the surrogate never over-states the radius.

\emph{Adversarial branch.} Empirical robustness at larger budgets is added by a three-step inner attack inside the same set: with $\delta^{(0)}\sim\mathcal N(0,10^{-6}I)$ and $k=0,1,2$,
\begin{equation}\label{eq:pgd}
\delta^{(k+1)}=\Pi_{\varepsilon_{\mathrm{AT}}}\!\Big(\delta^{(k)}+\alpha\,\tfrac{\nabla_\delta\mathrm{CE}(f(x+\Lambda_\rho\delta^{(k)}),y)}{\norm{\nabla_\delta\mathrm{CE}(f(x+\Lambda_\rho\delta^{(k)}),y)}_2}\Big),
\end{equation}
with $\alpha=2.5\varepsilon_{\mathrm{AT}}/3$, applied as $x+\Lambda_\rho\delta^{(3)}$ and held constant in the backward pass. The objective is the equal mixture
\begin{equation}\label{eq:loss}
\mathcal L=\tfrac12\mathbb E\,\mathrm{CE}(\tilde z(x,y),y)+\tfrac12\mathbb E\,\mathrm{CE}(f(x+\Lambda_\rho\delta^{(3)}),y),
\end{equation}
minimized with Adam (learning rate $10^{-3}$, batch 1024, 15 epochs) with $\rho=4$, $\varepsilon_{\mathrm{tr}}=1$ and $\varepsilon_{\mathrm{AT}}=2$ on all datasets (Algorithm~\ref{alg:train}). The adversarial branch uses plain logits, so the two terms are not redundant. The first constrains the Lipschitz-based radius at the target $\varepsilon_{\mathrm{tr}}$. The second constrains the loss at an empirical worst case.

\begin{algorithm}[!t]
\caption{Certificate-aware hybrid training (one epoch)}\label{alg:train}
\begin{algorithmic}[1]
\Require data, partition $(\Mset,\Ps,\Ph)$, $\rho,\varepsilon_{\mathrm{tr}},\varepsilon_{\mathrm{AT}}$, iterations $I$
\For{each mini-batch}
  \State $W_1\gets V_1/\sigma_1$; $W_l\gets\textsc{Bj\"orck}_I(V_l/\norm{V_l}_2)$, $l=2,3$
  \State $\bar L_1\gets(\sigma_{\Mset}^2+\rho^{-2}\sigma_{\Ps}^2)^{1/2}$, $\sigma_{\mathcal S}\approx\norm{W_1E_{\mathcal S}}_2$ (power iteration)
  \State $D_{yj}\gets\norm{w_y-w_j}_2$; \ $\delta\gets$ three PGD steps~\eqref{eq:pgd}
  \State $\mathcal L\gets\tfrac12\overline{\mathrm{CE}}(\tilde z)+\tfrac12\overline{\mathrm{CE}}(f(x+\Lambda_\rho\delta))$; Adam step
\EndFor
\Ensure frozen body $(W_l,b_l)_{l\le3}$, initial head $\theta_0=(W_4,b_4)$
\end{algorithmic}
\end{algorithm}

\begin{table}[!t]
\centering
\caption{Hyperparameters}
\label{tab:hyper}
\begin{threeparttable}
\footnotesize
\begin{tabular}{@{}p{0.36\columnwidth}p{0.58\columnwidth}@{}}
\toprule
Widths, activation & $(d,128,64,32,K)$, GroupSort-2 \\
Hidden layers $l=2,3$ & Bj\"orck, $I=20$ \\
First layer & spectral norm $1$, one power step per update \\
Cost, budgets & $\rho=4$; $\varepsilon_{\mathrm{tr}}=1$, $\varepsilon_{\mathrm{AT}}=2$ \\
Inner attack & 3 PGD steps, $\alpha=2.5\varepsilon_{\mathrm{AT}}/3$ \\
Mixture & $\tfrac12$ margin $+\ \tfrac12$ adversarial \\
Optimizer & Adam, lr $10^{-3}$, batch $1024$, $15$ epochs \\
Head adaptation & $\kappa=1.5$, $\gamma\in\{1,4\}$, window $n=256$ \\
Margin-aware loss & $\mu\in\{0,1,2\}$, $\beta\in\{0,\tfrac12\}$ \\
\bottomrule
\end{tabular}
\begin{tablenotes}
\footnotesize
\item[] \textit{Note:} Fixed before the multi-seed runs and identical on the three datasets.
\end{tablenotes}
\end{threeparttable}
\end{table}

\subsection{Certified inference}\label{sec:method:infer}
At export the exact spectral norms $\norm{W_l}_2$, the block norms $\norm{W_1E_{\Mset}}_2,\norm{W_1E_{\Ps}}_2$ and $\mathbf D=(D_{yj})$ are computed once by singular value decomposition, giving $\Lrho=\bar L_1(\rho)\prod_{l=2}^{3}\norm{W_l}_2$. For a deployed flow the detector returns $(\hat y,\hat r)$ with $\hat y=\argmax_kf_k(x)$ and
\begin{equation}\label{eq:rhat}
\hat r(x)=\min_{j\neq\hat y}\frac{f_{\hat y}(x)-f_j(x)}{\mathbf D_{\hat yj}\Lrho},
\end{equation}
so $\hat r(x)>\varepsilon$ certifies the output at budget $\varepsilon$ without knowledge of the label (Proposition~\ref{prop:cert}). The certificate costs $O(K)$ operations beyond the forward pass, with no sampling, in contrast to randomized smoothing, whose certificate needs hundreds to thousands of passes and is probabilistic \cite{cohen2019}.

\begin{proposition}[Certified radius]\label{prop:cert}
For $(x,y)$ correctly classified let $r_\rho(x)=\min_{j\neq y}g_j(x)/(D_{yj}\Lrho)$. Then $\argmax_kf_k(x+\Delta)=y$ for every $\Delta\in V$ with $\norm{\Delta}_\rho<r_\rho(x)$.
\end{proposition}
\begin{proof}
By Cauchy--Schwarz and~\eqref{eq:prop}, $g_j(x+\Delta)\ge g_j(x)-D_{yj}\Lrho\norm{\Delta}_\rho>0$ whenever $\norm{\Delta}_\rho<g_j(x)/(D_{yj}\Lrho)$.
\end{proof}

\subsection{Online head adaptation with closed-form recertification}\label{sec:method:adapt}
With the body frozen, let $\tilde\varphi(x)=(h_3(x),1)$ and $\theta=(W_4,b_4)$, so $z=\theta\tilde\varphi$. The head is confined to the ball $\Theta=\{\norm{\theta}_F\le R_\Theta\}$, $R_\Theta=\kappa\norm{\theta_0}_F$ with $\kappa=1.5$, which caps every head distance, $D_{yj}\le\sqrt2R_\Theta$, so the certificate loses at most a bounded factor through adaptation. In round $t$ a window $\{(x_i,y_i)\}_{i\le n}$ with weights $s_i$ of mean one is revealed, and with $c=\mu\Lrho$, $\mu\ge0$,
\begin{equation}\label{eq:lt}
\ell_t(\theta)=\frac1n\sum_{i}s_i\,\mathrm{CE}\Big(\theta\tilde\varphi(x_i)+c\,\mathbf D_{y_i\cdot}(\theta)\odot(\mathbf 1-e_{y_i}),\,y_i\Big),
\end{equation}
where $\mathbf D_{yj}(\theta)=\norm{(\theta_y-\theta_j)_{1:n_3}}_2$. Here $\mu=0$ is plain weighted cross-entropy and $\mu>0$ is the head-adaptation analog of~\eqref{eq:zadj}; weights $s_i\propto(N_{y_i}+1)^{-\beta}$ with class counts $N_k$ give the class-balanced variant ($\beta=\tfrac12$).
\begin{lemma}[Convexity and gradient bound]\label{lem:conv}
$\ell_t$ is convex, and with $R_h\ge\sup_x\norm{h_3(x)}_2$, $G=\sqrt{2(R_h^2+1)}$ and $s_{\max}=\max_is_i$, $\norm{\nabla\ell_t(\theta)}_F\le s_{\max}(G+\sqrt2c)$.
\end{lemma}
Convexity holds because each adjusted logit is a linear plus a convex function of $\theta$, and the log-sum-exp is convex and non-decreasing. The gradient is $(p-e_y)\tilde\varphi^\top+c\sum_{j\ne y}p_j(e_y-e_j)u_{yj}^\top$ with $u_{yj}$ a unit vector. Its two terms have norms at most $G$ and $\sqrt2c$. The head is updated by projected online gradient descent,
\begin{equation}\label{eq:ogd}
\theta_{t+1}=\Pi_\Theta\big(\theta_t-\eta_t\nabla\ell_t(\theta_t)\big),\qquad\eta_t=\gamma\frac{2R_\Theta}{G\sqrt t},
\end{equation}
with $\gamma=1$ the step prescribed by the regret analysis (Theorem~\ref{thm:regret}); we also report $\gamma=4$ and flag the deviation. After each update only the head distances change, so the certificate is recomputed exactly from $\mathbf D(\theta_{t+1})$ at cost $O(K^2n_3)$ while $\Lrho$ is unchanged. A round costs one body pass per flow plus $O(nKn_3)$ for the head step, and the mutable state is the $K(n_3+1)$ head entries. Adapting only the head keeps~\eqref{eq:lt} convex, which the regret bound needs, and avoids a full re-certification. The price is that adaptation can re-weight features the body already extracts but cannot learn new ones.

\begin{algorithm}[!t]
\caption{One adaptation round (head only)}\label{alg:adapt}
\begin{algorithmic}[1]
\Require frozen body, head $\theta_t$, constants $\Lrho$, $R_\Theta$, $G$, round $t$
\State features $\tilde\varphi_i\gets(h_3(x_i),1)$ for the window; cache them
\State predictions $\hat y_i=\argmax\theta_t\tilde\varphi_i$ and radii $\hat r_i$ by~\eqref{eq:rhat} with $\mathbf D(\theta_t)$
\State \textbf{when labels arrive:} update counts $N_k$ and weights $s_i$
\State $\theta_{t+1}\gets\Pi_\Theta\big(\theta_t-\gamma\tfrac{2R_\Theta}{G\sqrt t}\nabla\ell_t(\theta_t)\big)$ with $\ell_t$ from~\eqref{eq:lt}
\State recompute $\mathbf D(\theta_{t+1})$; all later radii use it
\end{algorithmic}
\end{algorithm}

The certificate is the pairwise-margin Lipschitz certificate of \cite{tsuzuku2018,leino2021}, orthonormal layers with sorting activations follow \cite{anil2019,li2019}, and~\eqref{eq:zadj} is a logit-space version of Lipschitz-margin training \cite{tsuzuku2018}. What differs is the cost-weighted geometry, which is the reason the first layer is not orthonormalized. The adversarial branch also lies inside the same set. Finally, the head-only online stage with exact recertification has no counterpart in the certified-training literature we are aware of.

% =====================================================================
\section{Theory}\label{sec:theory}
There are three guarantees, each tied to one component. \textbf{(G1)} The radius $\hat r(x)$ is sound under the cost-weighted set, monotone in $\rho$, and survives any change of head; its looseness factorizes into three interpretable factors. \textbf{(G2)} The margin branch upper-bounds the fraction of training flows not certified at the target budget, and the test estimate of certified accuracy carries a distribution-free confidence bound. \textbf{(G3)} The head update has $O(\sqrt T)$ regret against the best fixed head in $\Theta$, also against an adaptive adversary, and the certificate moves by a controlled amount per update. Table~\ref{tab:guarantees} summarizes what each result guarantees, what it needs and where it is audited. We claim no generalization bound for the adversarial branch and no guarantee outside $\Bset{\rho}{\varepsilon}$. Let $P=\prod_{l\ge2}\norm{W_l}_2$, $\Lrho=\bar L_1(\rho)P$, $D_{yj}(\theta)=\norm{w_y-w_j}_2$, and let $R_h$ bound $\norm{h_{L-1}}_2$ on every flow the detector can see (it exists: on the clipped input box $\norm{h_{L-1}(x)}_2\le\norm{h_{L-1}(0)}_2+10\sqrt d$).

\begin{table*}[!t]
\centering
\caption{Guarantee Map}
\label{tab:guarantees}
\begin{threeparttable}
\footnotesize
\begin{tabular}{@{}p{3.1cm}p{5.2cm}p{4.3cm}p{4.2cm}@{}}
\toprule
Result & Guarantee & Needs & Audit \\
\midrule
Theorem~\ref{thm:cert} & decision constant on $\{\norm{\Delta}_\rho<\hat r(x)\}$ & non-expansive activations; exact $\norm{W_l}_2$; $\Delta_{\Ph}=0$ & zero soundness violations under T1 attacks \\
Proposition~\ref{prop:exact} & certificate $\le$ linearized radius, equal to the true radius in an affine region; looseness is a product of three factors & activation pattern constant on the ball & tightness ratio $\kappa_{\mathcal A}$ \\
Proposition~\ref{prop:trainbound} & certified training error at $\varepsilon_{\mathrm{tr}}\le2\mathcal L/\ln2$ & margin-augmented loss~\eqref{eq:loss} & certified accuracy at $\varepsilon=1$ \\
Proposition~\ref{prop:hoeff} & $\mathrm{CA}\ge$ test estimate $-\sqrt{\ln(1/\delta)/2n}$ & i.i.d.\ test flows & flows per class \\
Theorem~\ref{thm:regret}, Cor.~\ref{cor:regcert} & $O(R_\Theta G\sqrt T)$ regret; non-certified rate $\le$ comparator loss$/\ln2+O(T^{-1/2})$ & convexity (Lemma~\ref{lem:conv}); honest feedback & recall on new families; certified accuracy after adaptation \\
Proposition~\ref{prop:stab} & radius changes at most linearly in $\norm{\Delta\theta}_F$ & bounded features $R_h$ & recertification after each round \\
\bottomrule
\end{tabular}
\begin{tablenotes}
\footnotesize
\item[] \textit{Note:} ``Audit'' names the empirical check in Section~\ref{sec:results} that would expose an error in the statement or its implementation.
\end{tablenotes}
\end{threeparttable}
\end{table*}

\subsection{Certified radius}\label{sec:theory:cert}
\begin{theorem}[One-pass certificate]\label{thm:cert}
Let $\hat y=\hat y(x)$ and $\hat r$ be as in~\eqref{eq:rhat}, with exact spectral norms.
(i)~\emph{Soundness:} $\hat y(x+\Delta)=\hat y(x)$ for every $\Delta\in V$ with $\norm{\Delta}_\rho<\hat r(x)$; hence the decision is constant on $\Bset{\rho}{\varepsilon}$ for $\varepsilon<\hat r(x)$.
(ii)~\emph{Monotonicity:} $\rho\mapsto\hat r_\rho(x)$ is non-decreasing on $[1,\infty)$ and bounded by $\hat r_\infty(x)=\min_{j\neq\hat y}g_j/(D_{\hat yj}\norm{W_1E_{\Mset}}_2P)$, the radius of the binary model, to which it converges.
(iii)~\emph{$\ell_\infty$ form:} the decision is constant on $\{\norm{\Delta}_\infty<\hat r/\sqrt{\neff(\rho)}\}\cap V$.
(iv)~\emph{Head invariance:} $\Lrho$ depends on $(W_l)_{l<L}$ and $\rho$ only, so for every head $\theta'$, (i) holds with $\hat r_{\theta'}$ computed from $D(\theta')$ and $g^{\theta'}$.
\end{theorem}
\begin{proof}[Proof sketch]
Fix $j\ne\hat y$ and $u=w_{\hat y}-w_j$. Then $g_j(x+\Delta)-g_j(x)=u^\top(h_{L-1}(x+\Delta)-h_{L-1}(x))\ge-D_{\hat yj}\Lrho\norm{\Delta}_\rho$ by~\eqref{eq:prop}, which is positive-preserving below the stated radius; minimizing over $j$ gives (i). For (ii), $\bar L_1(\rho)^2$ is non-increasing in $\rho$ with limit $\norm{W_1E_{\Mset}}_2^2$ while $P$ and the margins do not depend on $\rho$. (iii) is Proposition~\ref{prop:ball}(d), and (iv) holds because the proof of (i) uses the head only through $u$ and the margins.
\end{proof}
Point (iv) is what makes online adaptation compatible with certification, and (ii) shows that the cost model is not a cosmetic reweighting. The theorem is a statement in real arithmetic about the computed matrices. In floating point, $\norm{W_l}_2$ carries a relative error of the order of machine precision, and a rigorous implementation would round it upward. We do not, and the zero-violation audit of Section~\ref{sec:results} is an empirical check of the implementation, not a proof of numerical soundness.

\emph{Where the certificate is loose.} Let $M_l$ be the activation Jacobian at layer $l$ (a permutation matrix for GroupSort off its tie set). Let $u_j=w_{\hat y}-w_j$, and let $a_j=J(x)^\top u_j=W_1^\top v_j$ be the gradient of $g_j$, with $v_j=M_1^\top W_2^\top\cdots M_{L-1}^\top u_j$. Define the linearized radius $r_j^{\mathrm{lin}}=g_j/\norm{\Lambda_\rho a_j}_2$ and $r^{\mathrm{lin}}=\min_jr_j^{\mathrm{lin}}$.
\begin{proposition}[Exactness in an affine region and anatomy of the gap]\label{prop:exact}
Let $r_j=g_j/(D_{\hat yj}\Lrho)$ and $\bar\varepsilon$ the largest radius on which the activation pattern is constant on $x+\Bset{\rho}{\bar\varepsilon}$.
(i)~$\norm{\Lambda_\rho a_j}_2=\tau_jD_{\hat yj}\Lrho$ with $\tau_j=\beta\alpha_j\pi_j\in[0,1]$, where $\beta=L_1/\bar L_1\in[1/\sqrt2,1]$, $\alpha_j=\norm{\Lambda_\rho W_1^\top v_j}_2/(L_1\norm{v_j}_2)$ and $\pi_j=\norm{v_j}_2/(PD_{\hat yj})$; hence $\hat r\le r^{\mathrm{lin}}$.
(ii)~If $r^{\mathrm{lin}}<\bar\varepsilon$ then $R_\rho(x,\hat y)=r^{\mathrm{lin}}$; in general $R_\rho\ge\min\{r^{\mathrm{lin}},\bar\varepsilon\}$.
(iii)~$1\le r^{\mathrm{lin}}/\hat r\le1/\tau_{j^\star}\le\sqrt2\,\alpha_{j^\star}^{-1}\pi_{j^\star}^{-1}$ for $j^\star\in\argmin_jr_j$.
\end{proposition}
\begin{proof}[Proof sketch]
$\alpha_j,\pi_j\le1$ because $\norm{\Lambda_\rho W_1^\top}_2=L_1$ and every $M_l,W_l$ is a contraction; the identity follows by substitution. In an affine region $g_j(x+\Delta)=g_j+a_j^\top\Delta$ and the support function of Section~\ref{sec:threat:partition} gives $\min_{\Delta\in\Bset{\rho}{\varepsilon}}g_j(x+\Delta)=g_j-\varepsilon\norm{\Lambda_\rho a_j}_2$, positive iff $\varepsilon<r_j^{\mathrm{lin}}$; (iii) is $r^{\mathrm{lin}}=\min_jr_j/\tau_j$.
\end{proof}
Here $\beta$ is the price of the block relaxation of the first layer (at most $\sqrt2$). The factor $\alpha_j$ measures how well the back-propagated margin direction lines up with the top singular directions of $W_1$ in the cost-weighted metric. The certificate prices every direction at the worst case, whereas the gradient does not. The factor $\pi_j$ measures how much of $w_{\hat y}-w_j$ survives the body. It equals one only if every later $W_l^\top$ is isometric on the vector it receives. The Bj\"orck layers are therefore as tight as an orthonormal body can be while remaining sound. None of the three is guaranteed to be one, which is why we report the empirical ratio $\kappa_{\mathcal A}$ rather than claim tightness.

\subsection{Training objective and test estimate}\label{sec:theory:train}
Let $\widehat{\mathrm{CE}}_{\mathrm m}$ be the margin-branch loss on a training sample, so $\mathcal L=\tfrac12\widehat{\mathrm{CE}}_{\mathrm m}+\tfrac12\widehat{\mathrm{CE}}_{\mathrm{adv}}$ with $\widehat{\mathrm{CE}}_{\mathrm{adv}}\ge0$.
\begin{proposition}[Margin branch bounds the certified error]\label{prop:trainbound}
If $\norm{W_l}_2\le1$ for $l\ge2$, then $1-\mathrm{CA}_{\mathcal S}(\varepsilon_{\mathrm{tr}})\le\widehat{\mathrm{CE}}_{\mathrm m}/\ln2\le2\mathcal L/\ln2$ on the training sample $\mathcal S$.
\end{proposition}
\begin{proof}
If $r_i\le\varepsilon_{\mathrm{tr}}$ then $\tilde r_i\le r_i\le\varepsilon_{\mathrm{tr}}$ by Proposition~\ref{prop:surrogate}(ii), so $\mathrm{CE}(\tilde z_i,y_i)\ge\ln2$ by (iii); average $\1\{r_i\le\varepsilon_{\mathrm{tr}}\}\le\mathrm{CE}(\tilde z_i,y_i)/\ln2$.
\end{proof}
This is the formal reason the margin branch is needed: the adversarial branch alone leaves $\mathrm{CA}_{\mathcal S}$ unconstrained. For the deployment distribution we need a statement only about the \emph{estimate}, since Theorem~\ref{thm:cert} is pointwise.
\begin{proposition}[Confidence bound on certified accuracy]\label{prop:hoeff}
For i.i.d.\ test flows independent of the trained model and every $\delta\in(0,1)$, with probability at least $1-\delta$, $\mathrm{CA}(\varepsilon)\ge\widehat{\mathrm{CA}}(\varepsilon)-\sqrt{\ln(1/\delta)/(2n)}$, and likewise per class with $n$ replaced by the class count.
\end{proposition}
This is the one-sided Hoeffding inequality \cite{hoeffding1963}. For $n=10^5$ and $\delta=0.05$, the correction is below $0.004$. For a class with $20$ test flows it is $0.27$. This is why class-level scores are reported only for classes with at least $20$ test flows. Flows of one session are correlated, so the bound is indicative rather than exact.

\subsection{Regret of online head adaptation}\label{sec:theory:regret}
Let $\mathsf D=2R_\Theta$, $c=\mu\Lrho$ and $G_\star=s_{\max}(G+\sqrt2c)$ be the gradient bound of Lemma~\ref{lem:conv}.
\begin{theorem}[Regret of projected online gradient descent]\label{thm:regret}
Let $\theta_1=\theta_0$ and $(\ell_t)_{t\le T}$ be the convex losses of Lemma~\ref{lem:conv}, where $\ell_t$ may depend on $\theta_1,\dots,\theta_t$, on previous windows and on a tier-T2 adversary that observes $\theta_t$. With $g_t=\nabla\ell_t(\theta_t)$ and any $\theta^\star\in\Theta$:
(i)~$\sum_{t}(\ell_t(\theta_t)-\ell_t(\theta^\star))\le\frac{\mathsf DG\sqrt T}{2\gamma}+\frac{\gamma\mathsf D}{2G}\sum_{t}\frac{\norm{g_t}_F^2}{\sqrt t}$;
(ii)~the regret is at most $\mathsf D\sqrt T\big(\frac{G}{2\gamma}+\frac{\gamma G_\star^2}{G}\big)$;
(iii)~for $\mu=0$, no class weights and $\gamma=1$ it is at most $3R_\Theta G\sqrt T$.
\end{theorem}
\begin{proof}[Proof sketch]
Non-expansiveness of $\Pi_\Theta$ gives $\ip{g_t}{\theta_t-\theta^\star}\le(\norm{\theta_t-\theta^\star}_F^2-\norm{\theta_{t+1}-\theta^\star}_F^2)/(2\eta_t)+\tfrac{\eta_t}{2}\norm{g_t}_F^2$, and convexity gives $\ell_t(\theta_t)-\ell_t(\theta^\star)\le\ip{g_t}{\theta_t-\theta^\star}$ at the realized point, so adaptivity of the sequence is immaterial. Summing with the telescoping coefficients $1/\eta_t-1/\eta_{t-1}$ and $\norm{\theta_t-\theta^\star}_F\le\mathsf D$ gives the first term, $\mathsf D^2/(2\eta_T)$; the second sum is $\tfrac12\sum_t\eta_t\norm{g_t}_F^2$. For (ii) use $\norm{g_t}_F\le G_\star$ and $\sum_{t\le T}t^{-1/2}\le2\sqrt T$.
\end{proof}
Three remarks qualify the theorem. First, the rate $\sqrt T$ cannot be improved for general convex Lipschitz losses on a ball \cite{hazan2016}. The content of (i) is that the bound is data-dependent: it shrinks when the head already classifies the window confidently. Second, $\gamma=1$ minimizes neither bound. At $\gamma=4$, which we also report, the worst-case constant with $G_\star=G$ is $\tfrac18+4$ against $\tfrac32$. Hence $\gamma=4$ is an empirical setting that the analysis does not support. Third, the bound is on the surrogate $\ell_t$ and on static regret; it does not by itself bound recall on a new family. Let $e_t(\theta)$ be the weighted fraction of window flows not certified at radius $\mu$ for their true class.
\begin{corollary}[Regret bounds the rate of non-certified flows]\label{cor:regcert}
For every $\theta^\star\in\Theta$, $\frac1T\sum_te_t(\theta_t)\le\frac1{\ln2}\big(\frac1T\sum_t\ell_t(\theta^\star)+\frac{\mathsf D}{\sqrt T}(\frac{G}{2\gamma}+\frac{\gamma G_\star^2}{G})\big)$.
\end{corollary}
The proof is that $\ln2\cdot e_t(\theta)\le\ell_t(\theta)$ (a flow with radius at most $\mu$ has some adjusted wrong logit at least level with the true one, so $\mathrm{CE}\ge\ln2$) combined with Theorem~\ref{thm:regret}(ii). The right side is small only when some fixed head in $\Theta$ already has a small loss on the stream. That is the case when the new families are separable with margin $\mu$ in the frozen feature space. If no head in $\Theta$ separates them, the first term stays large however many rounds are used. This is the mechanism behind the dataset dependence of the adaptation results.
\begin{proposition}[Stability of the radius under head updates]\label{prop:stab}
For heads $\theta,\theta'$ with $s=\norm{\theta'-\theta}_F$ and a flow with $\norm{h_{L-1}(x)}_2\le R_h$: $\abs{g_j^{\theta'}-g_j^{\theta}}\le Gs$, $\abs{D_{yj}(\theta')-D_{yj}(\theta)}\le\sqrt2s$, and whenever $g_j^\theta>Gs$, $r_j^{\theta'}\ge(g_j^\theta-Gs)/((D_{yj}(\theta)+\sqrt2s)\Lrho)$. After one update~\eqref{eq:ogd}, $s\le\eta_tG_\star$.
\end{proposition}
A flow certified with slack therefore stays certified unless the head moves by an amount comparable to the slack, and $\eta_t\propto t^{-1/2}$ makes this movement vanish. With a constant step $\eta$ and any comparator sequence $(u_t)\subset\Theta$ of path length $P_T=\sum_t\norm{u_t-u_{t-1}}_F$, the dynamic regret is at most $(\mathsf D^2+2\mathsf DP_T)/(2\eta)+\eta TG_\star^2/2$. For the best $\eta$ this gives $G_\star\sqrt T(\mathsf D+\sqrt{2\mathsf DP_T})$, by the same telescoping with $u_t$ in place of $\theta^\star$. Tracking drift thus needs a non-vanishing step. The decaying schedule~\eqref{eq:ogd} gives the stronger static guarantee but cannot track. We therefore do not claim the tracking bound for the deployed schedule.

\emph{Computational cost and limits.} A certificate adds $O(K)$ operations to a forward pass and is deterministic. Smoothing needs $N$ stochastic passes, with $N$ in the hundreds to thousands, and returns a probabilistic guarantee \cite{cohen2019}. A round of adaptation costs $O(nKn_{3})$ for the gradient and $O(K^2n_{3})$ for recertification. The theory has four limits. First, the certificate covers $\Bset{\rho}{\varepsilon}$ only and is conservative by $1/\tau$. Second, soundness is stated in exact arithmetic. Third, the regret bounds concern convex surrogates under honest feedback and are vacuous when the frozen features do not separate new families. Fourth, the adversarial branch carries no guarantee.

% =====================================================================
\section{Experimental Setup}\label{sec:setup}
Every model is judged under the \emph{same} cost-weighted threat model with $\rho=4$, whatever threat model it was trained for; this single rule makes the comparisons commensurable. The experiments answer six questions: \textbf{RQ1}~how much of the test set is certified, at what clean accuracy, and how a one-pass certificate compares with randomized smoothing; \textbf{RQ2}~whether the cost-weighted model changes the outcome relative to an all-free or binary model; \textbf{RQ3}~whether the certificate is sound against the strongest attacks and how tight it is; \textbf{RQ4}~which components matter; \textbf{RQ5}~whether head-only adaptation recovers from new families and shift, and whether the regret analysis explains it; \textbf{RQ6}~what a certified decision, a smoothing certificate and an adaptation round cost on an edge device.

\subsection{Data, models and training}
We use CIC-IDS2017 \cite{sharafaldin2018} (enterprise traffic), UNSW-NB15 \cite{moustafa2015} (mixed synthetic and real traffic), and Edge-IIoTset \cite{ferrag2022} (IoT/IIoT testbed). Each is a multi-class problem with the attack family as label and benign traffic as one class (Table~\ref{tab:data}). Cleaning concatenates the eight daily CIC-IDS2017 files, strips whitespace from column names and removes the duplicated \texttt{Fwd Header Length.1} column; UNSW-NB15 is read with the 49-column schema of its documentation and labeled by attack category; for Edge-IIoTset the large file is read in chunks. For all three, identifier-like columns (addresses, timestamps) and rows with infinite or missing values are removed. At most $300{,}000$ training flows per class are kept, and classes with fewer than $50$ flows are dropped. The split is stratified with a fixed seed. The last $30{,}000$ training flows serve as a validation tail, used only for a few training constants before the multi-seed runs. No test flow is used for training, model selection or thresholds. The UNSW-NB15 partition is the \emph{strict} variant. In it, the source port, TTL values, and handshake timings are free, so the soft-protected set contains only features that depend on other flows or application-layer state. It is the more adversary-friendly of the two partitions considered.

All networks share the widths $(d,128,64,32,K)$ so differences come from the objective and constraints (Table~\ref{tab:models}). The compared models are: ours (O1); PGD-AT with $\varepsilon\in\{2,4\}$ \cite{madry2018} and TRADES with $\varepsilon=0.5$, $\beta=3$ \cite{zhang2019}, both ReLU MLPs trained inside $\Bset{4}{\varepsilon}$ with three-step PGD; a protected-only MLP that ignores the free features; a standard Lipschitz baseline with the same body as O1 \cite{tsuzuku2018,anil2019}; and randomized smoothing \cite{cohen2019}. The Lipschitz baseline is certified for the all-free ball and then re-judged under $\Bset{4}{\varepsilon}$. Randomized smoothing uses $\sigma\in\{1,2\}$ inside the weighted set, with noise scaled by $m_i$, $n_0=100$ selection samples, $n=2000$ estimation samples, and confidence $\alpha\in\{10^{-3},0.05\}$. It is evaluated at $B\in\{10,30,100,300,1000,2100\}$ passes. The adversarial-training baselines thus train against the same budget set as O1, and the standard Lipschitz baseline isolates the cost-weighted geometry from the architecture. O1 uses five seeds; baselines use five (Lipschitz and smoothing three) with comparisons on common seeds, and baselines train for 10 epochs against 15 for O1. Training ran on one NVIDIA T4 GPU with TensorFlow; certificates, attacks, smoothing and the edge benchmark use exported weights.

\begin{table*}[!t]
\centering
\caption{Compared Models}
\label{tab:models}
\begin{threeparttable}
\footnotesize
\begin{tabular}{@{}p{3.3cm}p{3.6cm}p{3.0cm}p{6.3cm}@{}}
\toprule
Model & Network & Training set & Objective and certificate \\
\midrule
\textbf{Ours (O1)} & Bj\"orck hidden layers, GroupSort-2, spectrally normalized first layer & $\Bset{4}{1}$ (margin), $\Bset{4}{2}$ (PGD) & margin-augmented logits + 3-step PGD, $0.5/0.5$; deterministic, one pass (Theorem~\ref{thm:cert}) \\
PGD-AT, $\varepsilon\in\{2,4\}$ \cite{madry2018} & ReLU MLP & $\Bset{4}{\varepsilon}$ & $0.5\,\mathrm{CE}(x)+0.5\,\mathrm{CE}(x+\Delta)$, 3-step PGD; none \\
TRADES, $\varepsilon=0.5$, $\beta=3$ \cite{zhang2019} & ReLU MLP & $\Bset{4}{0.5}$ & $\mathrm{CE}+\beta\,\mathrm{KL}$ on 3-step PGD; none \\
Protected-only MLP & ReLU MLP on $\Ps\cup\Ph$ only & clean data & cross-entropy; none (still attackable through $\Ps$) \\
Standard Lipschitz, all free \cite{tsuzuku2018,anil2019} & same body as O1 & $\Bset{1}{\cdot}$ on all $d$ features & O1 objective with $\rho=1$ and no protected set; certified for the all-free ball, then \emph{re-judged} under $\Bset{4}{\varepsilon}$ \\
Randomized smoothing, $\sigma\in\{1,2\}$ \cite{cohen2019} & ReLU MLP trained with Gaussian noise & noise on $\Mset\cup\Ps$ scaled by $m$ & Cohen et al.\ certificate; probabilistic, up to $2100$ passes per flow \\
\bottomrule
\end{tabular}
\begin{tablenotes}
\footnotesize
\item[] \textit{Note:} ``Training set'' is the perturbation set a model sees in training; \emph{every} model is evaluated under $\Bset{4}{\varepsilon}$ with the hard-protected set fixed. ``Certificate'' states whether the model carries a one-pass certificate.
\end{tablenotes}
\end{threeparttable}
\end{table*}

\subsection{Evaluation protocol}
We report $\varepsilon\in\{1,2,4\}$; at $\rho=4$ the largest budget lets the adversary move a free feature by four standard deviations or one soft-protected feature by one. Metrics are clean accuracy, certified accuracy cert@$\varepsilon$, and attacked accuracy att@$\varepsilon$. Attacked accuracy is measured under the worst of PGD with margin objective (50 steps, 2 restarts), APGD-CE, and APGD-DLR (100 iterations) \cite{madry2018,croce2020}. We also report macro-F1 over classes with at least $20$ test flows (the threshold is motivated by Proposition~\ref{prop:hoeff}). Certified and clean metrics use the full evaluation set; attacked accuracy uses a common random subset of $10{,}000$ flows. The final model and the two PGD-AT baselines are additionally attacked on $3000$ flows. The attacks are PGD ($100$ steps, $10$ restarts), the same APGD attacks, targeted APGD-T against the $\min\{9,K-1\}$ most competitive classes, and transfer attacks. A score-based NES attack \cite{ilyas2018} and random search are run on the first $1000$ flows. A score-based NES attack \cite{ilyas2018} and random search are run on the first $1000$ flows. For the soundness audit we attack flows with positive radius at $0.99\hat r(x)$ with the strongest attacks (no counterexample may exist by Proposition~\ref{prop:chain}) and, as a positive control, at $1.5\hat r(x)$. The empirical radius is obtained by bisection ($12$ halvings from an upper bound of $8$) on $2000$ flows with PGD-100. Results are means and standard deviations over seeds. We report paired $t$-tests over shared seeds ($n=5$ against PGD-AT, TRADES, and the protected-only model; $n=3$ against the standard Lipschitz baseline) and treat them as descriptive, since with so few seeds we emphasize effect sizes. Per-flow quantities (tightness, radii) are medians and quartiles over flows of the seed-0 model. Class-level estimates carry the Hoeffding tolerance of Proposition~\ref{prop:hoeff} and are not tested.

\subsection{Drift streams, ablations and edge protocol}
The test set is split into a \textsc{stream} half that feeds the online learner and a \textsc{hold} half that is never used for adaptation. A stream has $T=100$ rounds of $n=256$ flows, with honest labels revealed after each window, over three stream seeds. In scenario~A the third and fourth largest attack classes are removed from training for both O1 and PGD-AT. From round $21$ on, they make up $25\%$ of every window. We report recall early (rounds $21$--$30$) and late (last $20$), the benign false-alarm rate, and the certified and attacked accuracy of the final head on \textsc{hold}, against a reference trained with the families. In scenario~B all flows are translated by a fixed vector of norm $3$ on the free features. Learners are plain CE ($\mu=0$), class-balanced, and the certificate-aware loss with $\mu\in\{1,2\}$ with and without balancing, at $\gamma\in\{1,4\}$ and $\kappa=1.5$; PGD-AT adapts its head with the same update without a certificate. In the adaptation game a tier-T2 adversary perturbs each window with a $30$-step PGD best response to the current head at $\varepsilon\in\{2,4\}$. We report accuracy under attack, the certified fraction, the realized regret against the best fixed head in hindsight and the data-dependent bound of Theorem~\ref{thm:regret}(i) from the realized gradients.

Ablations remove or change one component at a time, with two seeds on CIC-IDS2017 and UNSW-NB15. The variants are: no margin term, no adversarial branch, ReLU on orthonormal layers, ReLU with plain spectral normalization, mixture weights $0.25$ and $0.75$, the destination port made soft-protected, and margin target $\varepsilon_{\mathrm{tr}}=2$. The cost-multiplier study (RQ2) uses the spectrally normalized network that preceded the orthonormal layers, so its absolute numbers differ from the main table. The edge benchmark runs on a Raspberry Pi~5 (Cortex-A76) with a pure-numpy float32 implementation of the exported weights, for the seed-0 O1 and PGD-AT($\varepsilon=2$) models. It measures latency over $3000$ repetitions, throughput at several batch sizes, a $20$\,s sustained-load phase with temperature and throttling flags, memory, the cost of a smoothing vote with $100$ and $1000$ passes, and one adaptation round. Baselines are not tuned beyond the budgets listed (we report two PGD-AT budgets to show the sensitivity). Attacked accuracy is measured on a $10{,}000$-flow subset, and the black-box rows are upper bounds for the remaining flows. The threat model is a flow-feature model (Assumption~\ref{ass:contain}), and no packet-level attack is run. Seeds vary training only, so standard deviations exclude data-resampling variance. Flows of one capture session may appear on both sides of the split, as in most public benchmarks.

% =====================================================================
\section{Results}\label{sec:results}
All models are judged under the cost-weighted model ($\rho=4$, destination port hard-protected) unless stated. ``Points'' are percentage points. The value after $\pm$ is the standard deviation over training seeds on one fixed split.

\subsection{RQ1: certified accuracy and the price of a single pass}\label{sec:res:cert}
Table~\ref{tab:main} is the central result. The final model certifies $0.929$, $0.873$ and $0.545$ of the CIC-IDS2017 test flows at $\varepsilon=1,2,4$. On UNSW-NB15 it certifies $0.969$, $0.954$ and $0.369$, and on Edge-IIoTset $0.994$, $0.952$ and $0.001$. The clean accuracy is $0.961$, $0.973$ and $0.997$ on the three datasets. The audit finds no violation in the $43{,}943$ audited tests of the three final models. At $\varepsilon\le2$ the certificate is useful on all datasets. At $\varepsilon=4$ it is useful on CIC-IDS2017, modest on UNSW-NB15, and absent on Edge-IIoTset. On Edge-IIoTset the radius of almost every flow lies below $4$, although the model is attack-robust to a large extent ($0.727$).

\begin{table*}[!t]
\centering
\caption{Main Comparison Under the Cost-Weighted Threat Model}
\label{tab:main}
\begin{threeparttable}
\scriptsize
\setlength{\tabcolsep}{2.2pt}
\renewcommand{\arraystretch}{1.02}
\begin{tabular}{@{}l c *{8}{r} r@{}}
\toprule
Model & $n$ & Clean & F1$_{\ge20}$ & cert@1 & cert@2 & cert@4 & att@1 & att@2 & att@4 & viol./tests \\
\midrule
\multicolumn{11}{@{}l}{\textit{CIC-IDS2017}}\\
Ours (O1) & 5 & 0.961$_{\pm.003}$ & 0.723$_{\pm.004}$ & \textbf{0.929}$_{\pm.001}$ & \textbf{0.873}$_{\pm.002}$ & \textbf{0.545}$_{\pm.024}$ & \textbf{0.947}$_{\pm.003}$ & \textbf{0.926}$_{\pm.001}$ & 0.836$_{\pm.002}$ & 0/14408 \\
PGD-AT ($\varepsilon{=}2$) & 5 & 0.968$_{\pm.003}$ & 0.742$_{\pm.004}$ & -- & -- & -- & 0.936$_{\pm.001}$ & 0.921$_{\pm.002}$ & 0.769$_{\pm.011}$ & -- \\
PGD-AT ($\varepsilon{=}4$) & 5 & 0.969$_{\pm.001}$ & 0.734$_{\pm.004}$ & -- & -- & -- & 0.914$_{\pm.010}$ & 0.882$_{\pm.007}$ & \textbf{0.840}$_{\pm.005}$ & -- \\
TRADES & 5 & 0.963$_{\pm.001}$ & \textbf{0.745}$_{\pm.004}$ & -- & -- & -- & 0.940$_{\pm.001}$ & 0.796$_{\pm.009}$ & 0.392$_{\pm.037}$ & -- \\
Protected-only MLP & 5 & \textbf{0.979}$_{\pm.003}$ & 0.721$_{\pm.014}$ & -- & -- & -- & 0.015$_{\pm.013}$ & 0.005$_{\pm.008}$ & 0.001$_{\pm.001}$ & -- \\
Std.\ Lipschitz, all free & 3 & 0.940$_{\pm.000}$ & 0.518$_{\pm.023}$ & 0.831$_{\pm.003}$ & 0.516$_{\pm.020}$ & 0.010$_{\pm.004}$ & 0.892$_{\pm.002}$ & 0.797$_{\pm.002}$ & 0.456$_{\pm.014}$ & 0/8429 \\
\midrule
\multicolumn{11}{@{}l}{\textit{UNSW-NB15}}\\
Ours (O1) & 5 & 0.973$_{\pm.000}$ & 0.534$_{\pm.004}$ & \textbf{0.969}$_{\pm.001}$ & \textbf{0.954}$_{\pm.003}$ & \textbf{0.369}$_{\pm.039}$ & 0.972$_{\pm.000}$ & 0.970$_{\pm.000}$ & 0.699$_{\pm.008}$ & 0/14591 \\
PGD-AT ($\varepsilon{=}2$) & 5 & 0.973$_{\pm.000}$ & 0.547$_{\pm.004}$ & -- & -- & -- & \textbf{0.973}$_{\pm.000}$ & \textbf{0.971}$_{\pm.000}$ & 0.233$_{\pm.063}$ & -- \\
PGD-AT ($\varepsilon{=}4$) & 5 & 0.973$_{\pm.000}$ & 0.540$_{\pm.003}$ & -- & -- & -- & 0.944$_{\pm.037}$ & 0.869$_{\pm.033}$ & \textbf{0.767}$_{\pm.042}$ & -- \\
TRADES & 5 & \textbf{0.974}$_{\pm.000}$ & \textbf{0.573}$_{\pm.015}$ & -- & -- & -- & 0.968$_{\pm.003}$ & 0.473$_{\pm.046}$ & 0.002$_{\pm.000}$ & -- \\
Protected-only MLP & 5 & 0.973$_{\pm.000}$ & 0.553$_{\pm.015}$ & -- & -- & -- & 0.910$_{\pm.015}$ & 0.420$_{\pm.029}$ & 0.028$_{\pm.007}$ & -- \\
Std.\ Lipschitz, all free & 3 & 0.964$_{\pm.000}$ & 0.333$_{\pm.002}$ & 0.876$_{\pm.005}$ & 0.790$_{\pm.010}$ & 0.086$_{\pm.002}$ & 0.905$_{\pm.006}$ & 0.859$_{\pm.000}$ & 0.222$_{\pm.016}$ & 0/8670 \\
\midrule
\multicolumn{11}{@{}l}{\textit{Edge-IIoTset}}\\
Ours (O1) & 5 & 0.997$_{\pm.000}$ & 0.858$_{\pm.004}$ & \textbf{0.994}$_{\pm.000}$ & \textbf{0.952}$_{\pm.017}$ & 0.001$_{\pm.000}$ & \textbf{0.996}$_{\pm.000}$ & \textbf{0.994}$_{\pm.000}$ & 0.727$_{\pm.019}$ & 0/14944 \\
PGD-AT ($\varepsilon{=}2$) & 5 & 0.998$_{\pm.000}$ & 0.902$_{\pm.031}$ & -- & -- & -- & 0.988$_{\pm.009}$ & 0.984$_{\pm.008}$ & 0.596$_{\pm.010}$ & -- \\
PGD-AT ($\varepsilon{=}4$) & 5 & 0.998$_{\pm.000}$ & 0.883$_{\pm.004}$ & -- & -- & -- & 0.955$_{\pm.010}$ & 0.839$_{\pm.077}$ & \textbf{0.753}$_{\pm.042}$ & -- \\
TRADES & 5 & \textbf{0.999}$_{\pm.000}$ & \textbf{0.928}$_{\pm.033}$ & -- & -- & -- & 0.987$_{\pm.008}$ & 0.932$_{\pm.020}$ & 0.052$_{\pm.056}$ & -- \\
Protected-only MLP & 5 & 0.998$_{\pm.000}$ & 0.887$_{\pm.004}$ & -- & -- & -- & 0.518$_{\pm.257}$ & 0.211$_{\pm.122}$ & 0.009$_{\pm.013}$ & -- \\
Std.\ Lipschitz, all free & 3 & 0.995$_{\pm.000}$ & 0.772$_{\pm.005}$ & 0.950$_{\pm.014}$ & 0.596$_{\pm.080}$ & \textbf{0.001}$_{\pm.000}$ & 0.985$_{\pm.002}$ & 0.923$_{\pm.011}$ & 0.143$_{\pm.042}$ & 0/8933 \\
\bottomrule
\end{tabular}

\begin{tablenotes}
\scriptsize
\item[] \textit{Note:} Threat model with $\rho=4$; entries are mean$_{\pm\mathrm{sd}}$ over $n$ seeds. cert@$\varepsilon$ is certified accuracy and att@$\varepsilon$ is accuracy under the worst of PGD, APGD-CE and APGD-DLR; `--' means no certificate. Bold marks the best mean among models that have the quantity. viol./tests counts soundness violations over the audited tests of all seeds.
\end{tablenotes}
\end{threeparttable}
\end{table*}

\emph{Against adversarial training.} PGD-AT, TRADES and the protected-only model have no certificate, so only empirical numbers compare. At $\varepsilon=2$ the attacked accuracy of O1 is at or above PGD-AT(2) on CIC-IDS2017 ($0.926$ against $0.921$) and Edge-IIoTset ($0.994$ against $0.984$), and within $0.1$ point on UNSW-NB15. At $\varepsilon=4$ it exceeds PGD-AT(2) by $6.7$, $46.6$ and $13.1$ points (paired, five seeds, $p<0.001$). PGD-AT(4), trained for the larger budget, is better at $\varepsilon=4$ on all three datasets (by $0.4$, $6.8$ and $2.6$ points), and TRADES collapses at $\varepsilon=4$. The protected-only model retains almost nothing under attack ($0.001$ to $0.028$ at $\varepsilon=4$), so robustness has to be built in the free coordinates.

\emph{What the certified model gives up.} Clean accuracy is lower than PGD-AT(2) by $0.7$, $0.05$ and $0.1$ points. F1 over classes with at least $20$ test flows is lower by $1.9$, $1.3$ and $4.4$ points (paired $p=0.004$, $0.013$, $0.035$; descriptive). TRADES has the best F1 everywhere. The standard Lipschitz baseline has the same body but all features free. It certifies far less at $\varepsilon=2$ ($0.516$, $0.790$, $0.596$ against $0.873$, $0.954$, $0.952$) and has a much lower F1. The cost-weighted partition is therefore what makes the Lipschitz certificate usable for flows. The cost of the certificate is real but small in clean accuracy. It is visible in the rare-class F1 and is largest on Edge-IIoTset, where F1 depends on a few small attack families. Training costs about $5\times$ the time of PGD-AT because every step runs the Bj\"orck iteration and a margin branch; this is a one-off cost.

\begin{figure*}[!t]
\centering
\includegraphics[width=\textwidth]{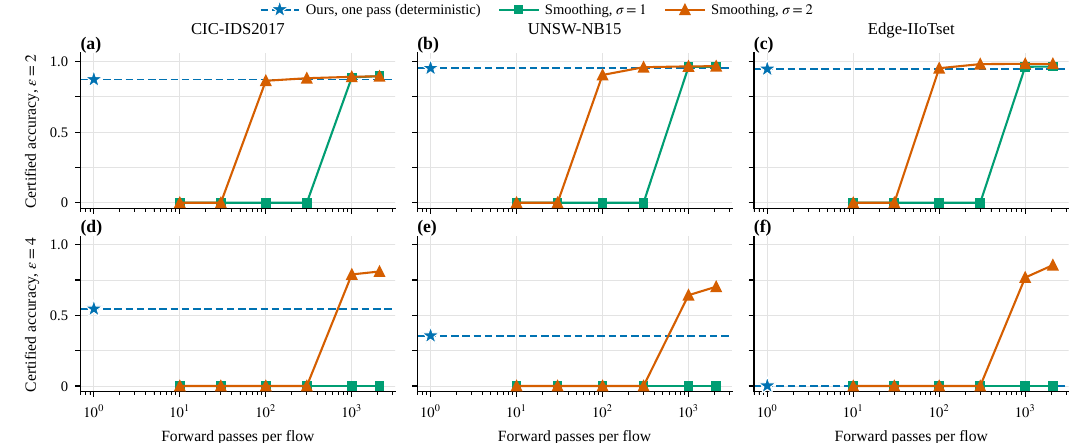}
\caption{Certification versus inference budget. Certified accuracy of randomized smoothing \cite{cohen2019} ($\alpha=10^{-3}$) as the number of forward passes per flow grows (logarithmic), for $\sigma=1$ and $\sigma=2$, at $\varepsilon=2$ (top) and $\varepsilon=4$ (bottom). The star is the one-pass model, and the dashed line extends it to all budgets. Smoothing certifies only after tens to hundreds of passes, and at $\varepsilon=4$ only after about a thousand. The one-pass model is within a few points of the plateau at $\varepsilon=2$ and far below it at $\varepsilon=4$.}
\label{fig:rs}
\end{figure*}

\emph{Against randomized smoothing.} Table~\ref{tab:rs} and Figure~\ref{fig:rs} compare the one-pass certificate with Cohen et al.\ smoothing \cite{cohen2019} for $B$ noisy passes per flow. Smoothed clean accuracy is within $1$ point of the one-pass clean accuracy, and the abstention rate at $\sigma=2$ is at most $2.5\%$ from $B=100$ on. Smoothing needs many passes before it certifies anything: at $\alpha=10^{-3}$ and $B=10$ it certifies nothing, and it certifies $\varepsilon=2$ only with $\sigma=2$ from $B=100$ ($\sigma=1$ from $B=1000$). With enough passes it is better than the one-pass certificate, but not by much for $\varepsilon\le2$. At $B=2100$ and $\sigma=2$, it reaches $0.934$, $0.896$, $0.811$ on CIC-IDS2017, $0.970$, $0.967$, $0.703$ on UNSW-NB15, and $0.985$, $0.984$, $0.856$ on Edge-IIoTset at $\varepsilon=1,2,4$. The one-pass model reaches $0.930$, $0.873$, $0.546$; $0.970$, $0.953$, $0.356$; and $0.994$, $0.947$, $0.001$ on the same seeds. The gap at $\varepsilon\le2$ is between $0$ and $3.7$ points, while at $\varepsilon=4$ it is $26.5$, $34.7$ and $85.5$ points. Matching the one-pass certified accuracy at $\varepsilon=2$ takes $100$ to $300$ passes, which at the measured latencies is $20$ to $60$ times the cost of a certified decision. The one-pass certificate is thus competitive with smoothing at small and moderate budgets and an order of magnitude cheaper. It is not competitive at $\varepsilon=4$, where the Lipschitz radius is too small to certify what smoothing certifies. We do not weigh the probabilistic guarantee of smoothing against the deterministic one here.

\begin{table}[!t]
\centering
\caption{Randomized Smoothing Versus the One-Pass Model}
\label{tab:rs}
\begin{threeparttable}
\footnotesize
\setlength{\tabcolsep}{4pt}
\begin{tabular}{@{}l r r r r r@{}}
\toprule
 & Passes $B$ & cert@1 & cert@2 & cert@4 & ms/flow \\
\midrule
\multicolumn{6}{@{}l}{\textit{CIC-IDS2017}}\\
Smoothing, $\sigma{=}2$ & 10 & 0.000 & 0.000 & 0.000 & 0.1 \\
Smoothing, $\sigma{=}2$ & 100 & 0.903 & 0.864 & 0.000 & 0.5 \\
Smoothing, $\sigma{=}2$ & 300 & 0.919 & 0.882 & 0.000 & 2.1 \\
Smoothing, $\sigma{=}2$ & 1000 & 0.931 & 0.892 & 0.790 & 4.9 \\
Smoothing, $\sigma{=}2$ & 2100 & 0.934 & 0.896 & 0.811 & 9.4 \\
\textbf{Ours (O1)} & 1 & \textbf{0.930} & \textbf{0.873} & \textbf{0.546} & 0.11 \\
\midrule
\multicolumn{6}{@{}l}{\textit{UNSW-NB15}}\\
Smoothing, $\sigma{=}2$ & 10 & 0.000 & 0.000 & 0.000 & 0.1 \\
Smoothing, $\sigma{=}2$ & 100 & 0.967 & 0.905 & 0.000 & 0.3 \\
Smoothing, $\sigma{=}2$ & 300 & 0.970 & 0.960 & 0.000 & 1.6 \\
Smoothing, $\sigma{=}2$ & 1000 & 0.970 & 0.966 & 0.643 & 3.6 \\
Smoothing, $\sigma{=}2$ & 2100 & 0.970 & 0.967 & 0.703 & 6.3 \\
\textbf{Ours (O1)} & 1 & \textbf{0.970} & \textbf{0.953} & \textbf{0.356} & 0.11 \\
\midrule
\multicolumn{6}{@{}l}{\textit{Edge-IIoTset}}\\
Smoothing, $\sigma{=}2$ & 10 & 0.000 & 0.000 & 0.000 & 0.1 \\
Smoothing, $\sigma{=}2$ & 100 & 0.984 & 0.953 & 0.000 & 0.5 \\
Smoothing, $\sigma{=}2$ & 300 & 0.984 & 0.982 & 0.000 & 1.4 \\
Smoothing, $\sigma{=}2$ & 1000 & 0.985 & 0.984 & 0.768 & 6.7 \\
Smoothing, $\sigma{=}2$ & 2100 & 0.985 & 0.984 & 0.856 & 10.2 \\
\textbf{Ours (O1)} & 1 & \textbf{0.994} & \textbf{0.947} & \textbf{0.001} & 0.11 \\
\bottomrule
\end{tabular}

\begin{tablenotes}
\footnotesize
\item[] \textit{Note:} Randomized smoothing with $\sigma=2$ and $\alpha=10^{-3}$ at a matched inference budget; mean over seeds 0--2 on the same test flows. ms/flow is the numpy-CPU time of one certificate.
\end{tablenotes}
\end{threeparttable}
\end{table}

\subsection{RQ2: the value of the cost-weighted threat model}\label{sec:res:threat}
Table~\ref{tab:threat} trains models for different threat models and judges them under $\rho=4$ and, for two of them, under the model in which every feature is free. Against the all-features-free model, the cost-weighted model has certified accuracy at $\varepsilon=2$ higher by $41.3$, $26.9$ and $41.2$ points on the three datasets, and a higher F1 by $23.1$, $19.5$ and $7.7$ points. Against the free-only model ($\rho=\infty$), it certifies $19.6$, $15.5$ and $10.1$ points more. The soft-protected cost is a genuine dial. Training with $\rho=1$ buys certified accuracy at $\varepsilon=4$ on CIC-IDS2017 and UNSW-NB15 ($0.572$ against $0.403$, $0.380$ against $0.278$). It costs $2.7$ and $4.4$ points of clean accuracy and $10.2$ and $8.4$ points of F1. On Edge-IIoTset, $\rho=1$ is better at $\varepsilon=2$ ($0.864$ against $0.779$), a result against our default.

\begin{table}[!t]
\centering
\caption{Value of the Cost-Weighted Threat Model}
\label{tab:threat}
\begin{threeparttable}
\footnotesize
\setlength{\tabcolsep}{3.3pt}
\begin{tabular}{@{}l l *{6}{r}@{}}
\toprule
Trained for & Judged under & Clean & F1$_{\ge20}$ & c@2 & c@4 & a@2 & a@4 \\
\midrule
\multicolumn{8}{@{}l}{\textit{CIC-IDS2017}}\\
$\rho{=}4$ (ours) & $\rho{=}4$ & 0.959 & 0.702 & 0.829 & 0.403 & 0.920 & 0.841 \\
$\rho{=}1$ & $\rho{=}4$ & 0.932 & 0.600 & 0.806 & 0.572 & 0.893 & 0.823 \\
$\rho{=}\infty$ & $\rho{=}4$ & 0.960 & 0.718 & 0.633 & 0.019 & 0.872 & 0.750 \\
all free & $\rho{=}4$ & 0.934 & 0.471 & 0.416 & 0.002 & 0.785 & 0.456 \\
$\rho{=}4$ (ours) & all free & 0.959 & 0.702 & 0.000 & 0.000 & 0.035 & 0.001 \\
all free & all free & 0.934 & 0.471 & 0.406 & 0.002 & 0.668 & 0.180 \\
\midrule
\multicolumn{8}{@{}l}{\textit{UNSW-NB15}}\\
$\rho{=}4$ (ours) & $\rho{=}4$ & 0.972 & 0.501 & 0.952 & 0.278 & 0.970 & 0.701 \\
$\rho{=}1$ & $\rho{=}4$ & 0.928 & 0.417 & 0.773 & 0.380 & 0.872 & 0.560 \\
$\rho{=}\infty$ & $\rho{=}4$ & 0.973 & 0.542 & 0.797 & 0.010 & 0.909 & 0.143 \\
all free & $\rho{=}4$ & 0.960 & 0.306 & 0.683 & 0.042 & 0.858 & 0.255 \\
$\rho{=}4$ (ours) & all free & 0.972 & 0.501 & 0.000 & 0.000 & 0.000 & 0.000 \\
all free & all free & 0.960 & 0.306 & 0.671 & 0.039 & 0.829 & 0.176 \\
\midrule
\multicolumn{8}{@{}l}{\textit{Edge-IIoTset}}\\
$\rho{=}4$ (ours) & $\rho{=}4$ & 0.997 & 0.845 & 0.779 & 0.001 & 0.993 & 0.730 \\
$\rho{=}1$ & $\rho{=}4$ & 0.994 & 0.773 & 0.864 & 0.000 & 0.964 & 0.626 \\
$\rho{=}\infty$ & $\rho{=}4$ & 0.998 & 0.862 & 0.678 & 0.001 & 0.873 & 0.614 \\
all free & $\rho{=}4$ & 0.994 & 0.768 & 0.367 & 0.000 & 0.919 & 0.246 \\
$\rho{=}4$ (ours) & all free & 0.997 & 0.845 & 0.000 & 0.000 & 0.032 & 0.000 \\
all free & all free & 0.994 & 0.768 & 0.330 & 0.000 & 0.900 & 0.046 \\
\bottomrule
\end{tabular}

\begin{tablenotes}
\footnotesize
\item[] \textit{Note:} Spectrally normalized GroupSort network, mean over seeds 0--2. Each model is trained for the threat in the first column and judged under the second. ``All free'' is the usual $\ell_2$ ball on every feature including the destination port, certified as in \cite{tsuzuku2018}.
\end{tablenotes}
\end{threeparttable}
\end{table}

The lower rows show what the assumption means. Judged with every feature free, the $\rho=4$ model has attacked accuracy at $\varepsilon=2$ of $0.035$, $0.000$ and $0.032$, and zero certified accuracy. The all-features-free model keeps $0.330$ to $0.671$ certified accuracy at $\varepsilon=2$ under that stronger adversary, at the price of clean accuracy and F1. The certificate is therefore a statement about a threat model the operator can defend (the destination port is fixed by the service being attacked), not a universal one. If the port can be changed freely, the all-features-free model is the right choice and ours is not.

\subsection{RQ3: attacks, soundness and tightness}\label{sec:res:attacks}
No PGD or APGD-T attack at $0.99\hat r(x)$ finds a counterexample in any audited flow (Table~\ref{tab:attacks}). The audit finds none in the $43{,}943$ tests of the final models and none in the $26{,}032$ tests of the standard Lipschitz baselines. Heads adapted online are also recertified without a violation ($26{,}415$ tests for heads adapted at $\varepsilon=2$). The positive control at $1.5\hat r(x)$ breaks $1432$ of $1500$ flows on UNSW-NB15 but only $67$ and $275$ on CIC-IDS2017 and Edge-IIoTset. This is what the tightness ratios predict. The median ratio of empirical to certified radius is $1.14$ on UNSW-NB15, $1.63$ on CIC-IDS2017, and $2.17$ on Edge-IIoTset. On the latter two, the true radius therefore lies beyond $1.5\hat r$ for most flows. The control is informative on UNSW-NB15 only; on the others the audit shows no counterexample inside $\hat r$ without showing that the attack would find one just outside.

\begin{table*}[!t]
\centering
\caption{Stronger Attacks, Soundness, and Tightness}
\label{tab:attacks}
\begin{threeparttable}
\scriptsize
\setlength{\tabcolsep}{3.4pt}
\begin{tabular}{@{}l l c *{6}{r} r@{}}
\toprule
Data & Model & $\varepsilon$ & PGD-100 & APGD-T & NES & Rand. & Worst WB & Ens. & Drop \\
\midrule
\multirow{6}{*}{CIC-IDS2017} & Ours (O1) & 2 & 0.921 & 0.922 & 0.949 & 0.956 & \textbf{0.921} & 0.921 & 0.0 \\
 &  & 4 & 0.829 & 0.837 & 0.918 & 0.951 & \textbf{0.825} & 0.828 & $-$0.3 \\
\cmidrule(l){2-10}
 & PGD-AT(2) & 2 & 0.914 & 0.913 & 0.954 & 0.958 & \textbf{0.913} & 0.914 & $-$0.1 \\
 &  & 4 & 0.772 & 0.762 & 0.933 & 0.956 & \textbf{0.741} & 0.754 & $-$1.3 \\
\cmidrule(l){2-10}
 & PGD-AT(4) & 2 & 0.883 & 0.874 & 0.952 & 0.952 & \textbf{0.871} & 0.892 & $-$2.0 \\
 &  & 4 & 0.841 & 0.826 & 0.940 & 0.944 & \textbf{0.823} & 0.836 & $-$1.3 \\
\midrule
\multirow{6}{*}{UNSW-NB15} & Ours (O1) & 2 & 0.970 & 0.969 & 0.972 & 0.973 & \textbf{0.969} & 0.969 & 0.0 \\
 &  & 4 & 0.674 & 0.665 & 0.883 & 0.973 & \textbf{0.663} & 0.666 & $-$0.2 \\
\cmidrule(l){2-10}
 & PGD-AT(2) & 2 & 0.971 & 0.971 & 0.972 & 0.972 & \textbf{0.971} & 0.971 & 0.0 \\
 &  & 4 & 0.322 & 0.271 & 0.810 & 0.972 & \textbf{0.267} & 0.307 & $-$4.0 \\
\cmidrule(l){2-10}
 & PGD-AT(4) & 2 & 0.830 & 0.828 & 0.924 & 0.954 & \textbf{0.827} & 0.829 & $-$0.2 \\
 &  & 4 & 0.781 & 0.762 & 0.916 & 0.924 & \textbf{0.732} & 0.751 & $-$2.0 \\
\midrule
\multirow{6}{*}{Edge-IIoTset} & Ours (O1) & 2 & 0.994 & 0.993 & 0.995 & 0.995 & \textbf{0.993} & 0.993 & 0.0 \\
 &  & 4 & 0.738 & 0.790 & 0.955 & 0.995 & \textbf{0.720} & 0.761 & $-$4.1 \\
\cmidrule(l){2-10}
 & PGD-AT(2) & 2 & 0.993 & 0.992 & 0.996 & 0.996 & \textbf{0.992} & 0.993 & $-$0.1 \\
 &  & 4 & 0.620 & 0.602 & 0.895 & 0.996 & \textbf{0.602} & 0.609 & $-$0.7 \\
\cmidrule(l){2-10}
 & PGD-AT(4) & 2 & 0.950 & 0.950 & 0.985 & 0.991 & \textbf{0.949} & 0.949 & 0.0 \\
 &  & 4 & 0.843 & 0.791 & 0.962 & 0.986 & \textbf{0.764} & 0.827 & $-$6.3 \\
\bottomrule
\end{tabular}

\vspace{3pt}
\begin{tabular}{@{}l r r r r r r r r@{}}
\toprule
Soundness audit & Viol./tests & PGD-100 at $0.99\hat r$ & APGD-T at $0.99\hat r$ & Broken at $1.5\hat r$ & $\kappa_{25}$ & $\kappa_{50}$ & $\kappa_{75}$ & $\kappa_{90}$ \\
\midrule
CIC-IDS2017 & 0/14408 & 0 & 0 & 67/1500 & 1.58 & 1.63 & 1.88 & 2.21 \\
UNSW-NB15 & 0/14591 & 0 & 0 & 1432/1500 & 1.12 & 1.14 & 1.21 & 1.25 \\
Edge-IIoTset & 0/14944 & 0 & 0 & 275/1500 & 2.01 & 2.17 & 2.31 & 2.47 \\
\bottomrule
\end{tabular}

\begin{tablenotes}
\scriptsize
\item[] \textit{Note:} Seed-0 models on $3000$ test flows; NES and random search use the first $1000$ and are upper bounds. Upper block: accuracy under each attack inside $\Bset{4}{\varepsilon}$. ``Worst WB'' is the minimum over all white-box attacks (including APGD-CE and APGD-DLR, not shown). ``Ens.'' is the PGD+APGD-CE+APGD-DLR ensemble of Table~\ref{tab:main}, and ``Drop'' is the points lost relative to it. Lower block: violations of Proposition~\ref{prop:chain}, flows broken at $1.5\hat r$ (positive control), and quartiles of $\kappa=\hat R_{\mathcal A}/\hat r$.
\end{tablenotes}
\end{threeparttable}
\end{table*}

Against the stronger attacks (Table~\ref{tab:attacks}), the strongest attack lowers the accuracy of O1 at $\varepsilon=2$ by at most $0.0$ points relative to the ensemble of Table~\ref{tab:main}. At $\varepsilon=4$ it lowers the accuracy by $0.3$ and $0.2$ points on CIC-IDS2017 and UNSW-NB15 and by $4.1$ points on Edge-IIoTset, where attacked accuracy falls from $0.761$ to $0.720$. The baselines suffer more (PGD-AT(2) loses $4.0$ points on UNSW-NB15 at $\varepsilon=4$, PGD-AT(4) $6.3$ on Edge-IIoTset). Targeted APGD-T is the strongest attack in most rows. Neither the black-box attack nor the random-search attack is ever stronger than the worst white-box attack, so there is no sign of gradient masking. The corrections do not change the ordering of O1 and PGD-AT(2) at $\varepsilon=4$ ($0.825$ against $0.741$, $0.663$ against $0.267$, $0.720$ against $0.602$). Against PGD-AT(4), O1 is level on CIC-IDS2017 ($0.825$ against $0.823$) and behind on UNSW-NB15 and Edge-IIoTset ($0.663$ against $0.732$, $0.720$ against $0.764$).

\begin{figure*}[!t]
\centering
\includegraphics[width=\textwidth]{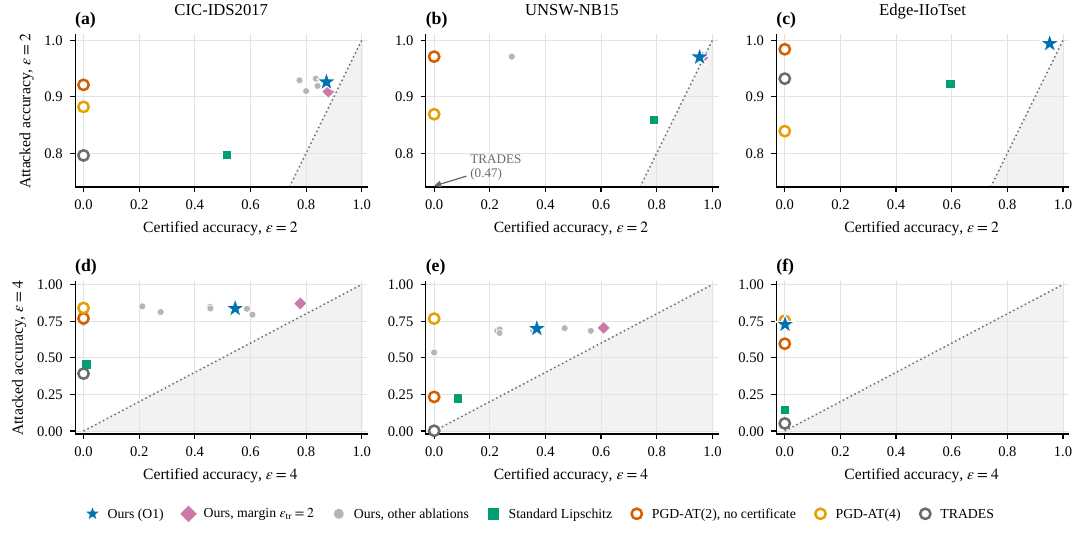}
\caption{Certified against attacked accuracy at $\varepsilon=2$ (top) and $\varepsilon=4$ (bottom). Each marker is a trained model. The dotted diagonal cannot be crossed by a sound certificate. The vertical gap is robustness that the model has but the certificate cannot prove. Baselines without a certificate sit on the left edge (hollow markers). Star: final model; diamond: margin 2.0; gray points: the other ablations (CIC-IDS2017 and UNSW-NB15 only).}
\label{fig:plane}
\end{figure*}

The quartiles of $\kappa$ range from $1.12$ to $2.47$ between the 25th and 90th percentile. A flow's empirical radius is therefore typically between $1.1$ and $2.2$ times its certified radius. Because $\hat R_{\mathcal A}\ge R_\rho$, the true looseness is smaller, but not negligible. Figure~\ref{fig:plane} shows what this means for each model. Every point lies above the diagonal, as it must. The vertical distance at $\varepsilon=4$ is the share of flows that the model withstands but cannot certify. The ablations move along this plane rather than off it. A larger training margin shifts points right at $\varepsilon=4$. Variants without the margin term fall close to the vertical axis. The standard Lipschitz baseline lies at or left of O1 at both budgets and below it in attacked accuracy.

\subsection{RQ4: which components matter}\label{sec:res:abl}
Table~\ref{tab:abl} changes one component at a time with two seeds per variant. Changes of about one point or less at $\varepsilon\le2$ are therefore within noise, and we read the $\varepsilon=4$ columns only when the change exceeds ten points. \emph{The margin term makes the model certifiable.} Without it, certified accuracy at $\varepsilon=2$ falls from $0.871$ to $0.000$ on CIC-IDS2017 and from $0.954$ to $0.279$ on UNSW-NB15 at unchanged clean accuracy. Attacked accuracy at $\varepsilon=4$ falls by $9.9$ and $15.6$ points. The adversarial branch alone yields robustness the radius cannot see. \emph{The adversarial branch is not what drives the certificate.} Removing it leaves certified accuracy at $\varepsilon\le2$ unchanged, raises it at $\varepsilon=4$ ($+7.5$ and $+22.8$ points), halves training time, and costs $1.2$ and $0.8$ points of F1. A mixture weight of $0.25$ gives a similar gain ($+5.5$, $+13.4$). The mixture of $0.5$ is thus defensible for empirical robustness but not the best for certified accuracy at $\varepsilon=4$, and we keep it for all main results. \emph{Orthonormal layers and GroupSort} help on CIC-IDS2017 (ReLU on orthonormal layers lowers certified accuracy by $1.8$, $3.1$, $7.8$ points) and are neutral on UNSW-NB15. Plain spectral normalization is worse, with F1 down by $11.6$ and $9.1$ points. \emph{Protecting the destination port matters.} Making it soft-protected and judging under the final threat reduces certified accuracy at $\varepsilon=2$ by $9.5$ points on CIC-IDS2017 and at $\varepsilon=4$ by $25.5$ and $10.0$ points. \emph{The margin target is a dial.} Raising it from $1$ to $2$ increases certified accuracy at $\varepsilon=4$ by $24.7$ and $27.4$ points. The cost is $1.0$ point of clean accuracy and $4.1$ points of F1 on CIC-IDS2017 ($1.1$ points of F1 on UNSW-NB15). It is the most effective single change for large budgets and is reported as an exploratory operating point.

\begin{table}[!t]
\centering
\caption{Ablations of the Final Model}
\label{tab:abl}
\scriptsize
\setlength{\tabcolsep}{2.3pt}
\resizebox{\columnwidth}{!}{\begin{tabular}{@{}l *{4}{r} @{\hspace{8pt}} *{4}{r}@{}}
\toprule
 & \multicolumn{4}{c}{CIC-IDS2017} & \multicolumn{4}{c}{UNSW-NB15} \\
\cmidrule(r{4pt}){2-5}\cmidrule(l){6-9}
Variant & F1$_{\ge20}$ & c@2 & c@4 & a@4 & F1$_{\ge20}$ & c@2 & c@4 & a@4 \\
\midrule
Final model O1 (absolute) & 0.725 & 0.871 & 0.532 & 0.838 & 0.536 & 0.954 & 0.335 & 0.692 \\
\midrule
No margin term & +.010 & $-$.871 & $-$.532 & $-$.099 & +.015 & $-$.675 & $-$.335 & $-$.156 \\
No adversarial term & $-$.012 & +.007 & +.075 & $-$.044 & $-$.008 & +.008 & +.228 & $-$.008 \\
ReLU, orthonormal & $-$.022 & $-$.031 & $-$.078 & +.010 & $-$.013 & $-$.004 & +.021 & $-$.005 \\
ReLU, spectral norm & $-$.116 & $-$.072 & $-$.322 & +.013 & $-$.091 & $-$.006 & $-$.108 & $-$.007 \\
Mixture weight 0.25 & $-$.002 & +.006 & +.055 & $-$.003 & $-$.007 & +.006 & +.134 & +.010 \\
Mixture weight 0.75 & $-$.001 & $-$.036 & $-$.076 & $-$.002 & +.004 & $-$.006 & $-$.100 & +.001 \\
Port soft-protected$^\dagger$ & +.001 & $-$.095 & $-$.255 & $-$.026 & $-$.001 & $-$.007 & $-$.100 & $-$.022 \\
Margin target $\varepsilon_{\mathrm{tr}}{=}2$ & $-$.041 & +.008 & +.247 & +.033 & $-$.011 & +.010 & +.274 & +.013 \\
\bottomrule
\end{tabular}
}
\par\vspace{3pt}
\parbox{\columnwidth}{\scriptsize\raggedright \textit{Note:} Two seeds. The first row is absolute. The others are the change relative to it on the same seeds, so differences of about $0.01$ or less at $\varepsilon\le2$ are within noise. c@$\varepsilon$ and a@$\varepsilon$ abbreviate cert@$\varepsilon$ and att@$\varepsilon$. $^\dagger$Judged under the same threat as every other row (port hard-protected).}
\end{table}

\subsection{RQ5: adaptation to new attack families and covariate shift}\label{sec:res:adapt}
\begin{figure*}[!t]
\centering
\includegraphics[width=\textwidth]{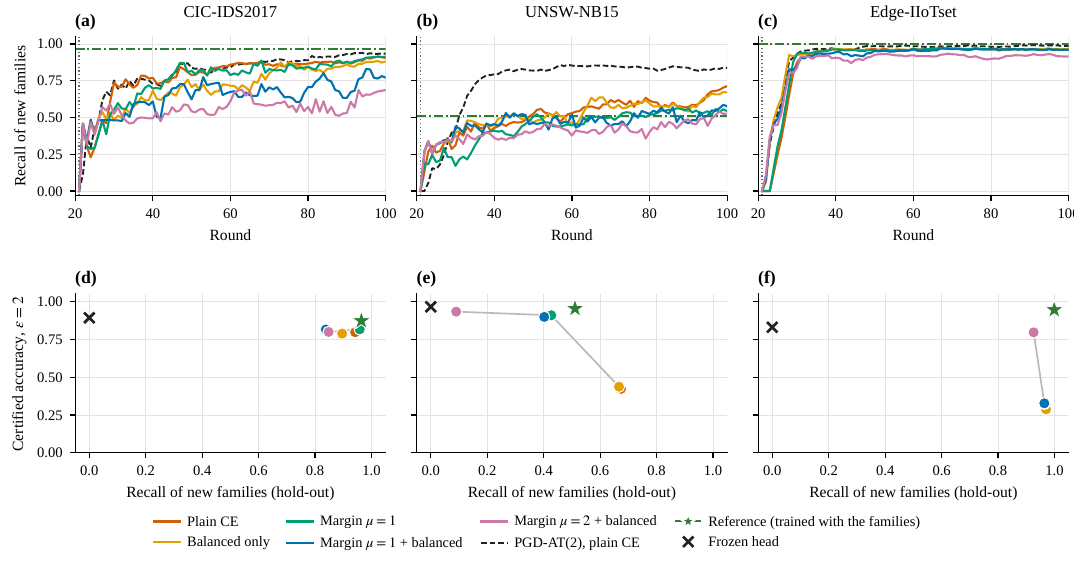}
\caption{Recovery from new attack families and the margin dial of adaptation. Top: recall of the two novel families (six-round mean over three stream seeds) as the stream proceeds, for five head-only learners (solid), PGD-AT(2) adapted with plain cross-entropy (dashed), and the reference trained with the families (dash-dot). The dotted line is the onset. Bottom: each marker is an adapted head on the held-out half (horizontal: recall of the novel families; vertical: certified accuracy at $\varepsilon=2$), with the frozen head (cross) and the reference (star). Larger margins move heads up and left, and no adapted head reaches the reference in both coordinates.}
\label{fig:adapt}
\end{figure*}

\emph{Scenario A.} Table~\ref{tab:adapt} reports head-only adaptation ($\gamma=4$, $\kappa=1.5$) when two families appear at round $21$. By construction the frozen head recalls none of them. With plain cross-entropy, late-stream recall rises to $0.889$, $0.633$ and $0.962$ on the three datasets, and to $0.942$, $0.674$ and $0.968$ on the held-out half. The reference trained with the families reaches $0.964$, $0.511$ and $0.999$. The adapted head is therefore within $2.2$ and $3.1$ points of it on CIC-IDS2017 and Edge-IIoTset, and above it on UNSW-NB15 (where the reference itself has low recall). Figure~\ref{fig:adapt}(a--c) shows the speed: about ten rounds on Edge-IIoTset, a gradual rise over $40$ to $80$ rounds on CIC-IDS2017, and a slow, incomplete rise on UNSW-NB15. Adapting the head of the uncertified PGD-AT(2) network gives a higher late recall on all three datasets ($0.929$, $0.834$, $0.987$). The certificate therefore does not give faster recovery, and the model with stronger recovery is the one without a certificate.

\emph{Adaptation erodes the certificate unless told to protect it.} The adapted head's certified accuracy at $\varepsilon=2$ is below the frozen head's in every plain-CE row: $0.797$ against $0.892$, $0.423$ against $0.965$ and $0.321$ against $0.830$. The margin-aware update protects it where it matters. With $\mu=1$, the certified accuracy on UNSW-NB15 is $0.909$ instead of $0.423$, at a cost of $24.7$ points of hold recall. With $\mu=2$ plus balancing on Edge-IIoTset, it is $0.796$ instead of $0.321$, at $4.2$ points of hold recall, with the best attacked accuracy of all adapted heads ($0.943$). Figure~\ref{fig:adapt}(d--f) shows the geometry. Moving from plain cross-entropy to a larger margin moves the head up (certified accuracy) and left (recall). The position on this curve is a decision that Proposition~\ref{prop:stab} does not resolve. On UNSW-NB15 the curve is steep and the largest margin gives up almost all hold recall ($0.090$), so no setting recovers both. Margin and balanced variants also raise the benign false-alarm rate (up to $0.065$ on CIC-IDS2017 and $0.144$ on UNSW-NB15, against $0.032$ and $0.002$ frozen). Closed-form recertification is reliable. Adapted heads keep zero violations over $26{,}415$ audited flows. For heads adapted against the $\varepsilon=2$ adversary, certified accuracy at $\varepsilon=2$ stays within $2.0$ points of the frozen head. Heads adapted against the $\varepsilon=4$ adversary lose $2.5$, $7.4$ and $0.3$ points of it and, on CIC-IDS2017, $23.2$ points of certified accuracy at $\varepsilon=4$.

\begin{table}[!t]
\centering
\caption{Head-Only Online Adaptation to Novel Attack Families}
\label{tab:adapt}
\begin{threeparttable}
\scriptsize
\setlength{\tabcolsep}{3.1pt}
\begin{tabular}{@{}l *{6}{r}@{}}
\toprule
Online learner & Clean & Rec.\ late & Rec.\ hold & FA & c@2 & a@2 \\
\midrule
\multicolumn{7}{@{}l}{\textit{CIC-IDS2017}}\\
Frozen head & 0.922 & 0.000 & 0.000 & 0.032 & 0.892 & 0.915 \\
Plain CE & 0.930 & 0.889 & 0.942 & 0.029 & 0.797 & 0.852 \\
Margin $\mu{=}1$ & 0.922 & 0.884 & 0.958 & 0.036 & 0.816 & 0.878 \\
Margin $\mu{=}2$ + bal. & 0.925 & 0.618 & 0.848 & 0.065 & 0.799 & 0.890 \\
PGD-AT(2), plain CE & -- & 0.929 & -- & 0.029 & -- & -- \\
Reference & 0.961 & -- & 0.964 & -- & 0.872 & 0.928 \\
\midrule
\multicolumn{7}{@{}l}{\textit{UNSW-NB15}}\\
Frozen head & 0.975 & 0.000 & 0.000 & 0.002 & 0.965 & 0.972 \\
Plain CE & 0.963 & 0.633 & 0.674 & 0.032 & 0.423 & 0.733 \\
Margin $\mu{=}1$ & 0.965 & 0.544 & 0.427 & 0.017 & 0.909 & 0.959 \\
Margin $\mu{=}2$ + bal. & 0.973 & 0.485 & 0.090 & 0.144 & 0.933 & 0.962 \\
PGD-AT(2), plain CE & -- & 0.834 & -- & 0.016 & -- & -- \\
Reference & 0.974 & -- & 0.511 & -- & 0.953 & 0.971 \\
\midrule
\multicolumn{7}{@{}l}{\textit{Edge-IIoTset}}\\
Frozen head & 0.844 & 0.000 & 0.000 & 0.001 & 0.830 & 0.845 \\
Plain CE & 0.989 & 0.962 & 0.968 & 0.003 & 0.321 & 0.836 \\
Margin $\mu{=}1$ & 0.987 & 0.961 & 0.964 & 0.003 & 0.324 & 0.908 \\
Margin $\mu{=}2$ + bal. & 0.981 & 0.922 & 0.926 & 0.002 & 0.796 & 0.943 \\
PGD-AT(2), plain CE & -- & 0.987 & -- & 0.002 & -- & -- \\
Reference & 0.997 & -- & 0.999 & -- & 0.945 & 0.993 \\
\bottomrule
\end{tabular}

\begin{tablenotes}
\scriptsize
\item[] \textit{Note:} Scenario A, $\gamma=4$, $\kappa=1.5$, three stream seeds. Clean, c@2 and a@2 are on the held-out half after the last round, with the adapted head recertified in closed form. `Rec.\ late' and `Rec.\ hold' are recall of the unseen families in the last 20 rounds and on \textsc{hold}. FA is the benign false-alarm rate in the last 20 rounds. Reference: trained with the families, frozen. Balanced variants appear in Fig.~\ref{fig:adapt}.
\end{tablenotes}
\end{threeparttable}
\end{table}

\emph{Scenario B and the adaptive adversary.} A translation of norm $3$ on the free features leaves frozen clean accuracy almost unchanged ($0.961$, $0.973$, $0.996$), and adaptation changes it by at most $0.4$ points. However, frozen certified accuracy at $\varepsilon=2$ drops to $0.833$, $0.587$ and $0.374$. Plain-CE adaptation changes it to $0.800$, $0.944$ and $0.362$. It repairs the certificate on UNSW-NB15, does nothing for Edge-IIoTset, and slightly reduces it on CIC-IDS2017. We did not diagnose why the shift hurts certification on Edge-IIoTset. It is plausible that a frozen body cannot be corrected through its head, but the experiment does not test this. We make no claim for head-only adaptation beyond these three cases. When a PGD adversary best-responds to the current head in every round, adaptation reduces evasion of attack flows at $\varepsilon=4$ from $4.5\%$ to $1.1\%$ on CIC-IDS2017 and from $8.1\%$ to $0.6\%$ on UNSW-NB15 (below $0.1\%$ on Edge-IIoTset). Stream accuracy is higher by $1.0$, $0.8$ and $4.9$ points. The frozen PGD-AT(2) head has lower evasion than frozen O1 on UNSW-NB15 at $\varepsilon=4$ ($1.0\%$ against $8.1\%$), so this is an advantage of adaptation and not of O1.

\begin{figure}[!t]
\centering
\includegraphics[width=\columnwidth]{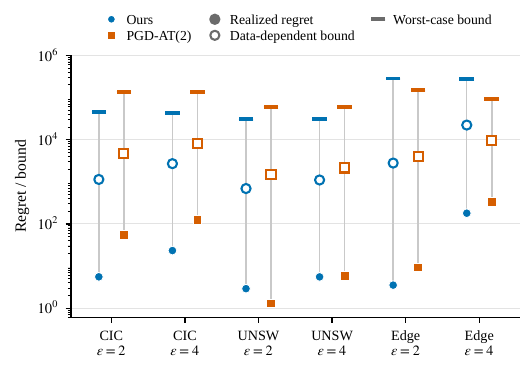}
\caption{Regret against its bounds for $T=100$ rounds. The plot shows realized regret (filled), the data-dependent bound (hollow), and the worst-case bound of Theorem~\ref{thm:regret} (dash), for O1 (circles) and PGD-AT(2) (squares). The axis is logarithmic, and a gray line joins realized regret to the worst-case bound. The bounds hold in all twelve cases and are loose by orders of magnitude.}
\label{fig:regret}
\end{figure}

\emph{Regret.} Figure~\ref{fig:regret} compares realized regret with the bounds of Theorem~\ref{thm:regret}. All twelve bounds hold. They are loose. The realized regret is between $0.09\%$ and $3.5\%$ of the data-dependent bound and between $0.001\%$ and $0.35\%$ of the worst-case bound. The analysis therefore explains \emph{that} the adapted head cannot do much worse than the best fixed head, not how much better it will be. The realized regret of O1 is lower than that of PGD-AT(2) in five of six dataset--budget pairs (for example $5.5$ against $54.5$ on CIC-IDS2017 at $\varepsilon=2$). However, the bound ranks the two models correctly in only four of six, and should not predict which adapts better.

\subsection{RQ6: cost on an edge device}\label{sec:res:edge}
\begin{figure*}[!t]
\centering
\includegraphics[width=\textwidth]{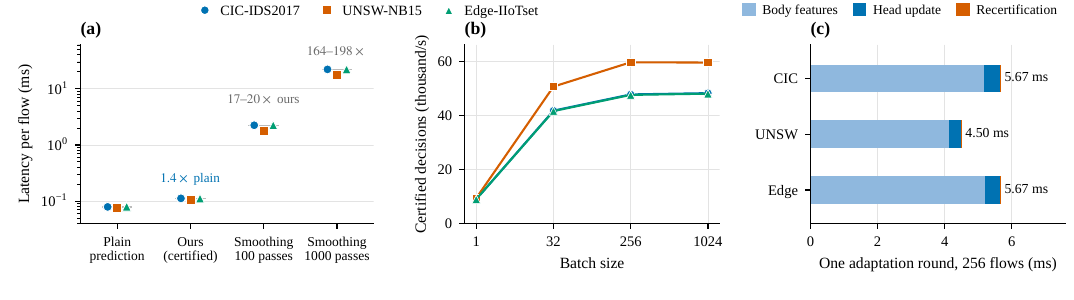}
\caption{Cost of certification on a Raspberry Pi~5. (a)~Median latency per flow (logarithmic) for plain prediction, the certified decision of O1, and smoothing votes with $100$ and $1000$ passes; each marker is one dataset. (b)~Throughput of certified decisions against batch size. (c)~One adaptation round on $256$ flows, split into body features, head update and recertification (the last is too small to see).}
\label{fig:edge}
\end{figure*}

A certified decision takes $0.11$\,ms per flow at the median ($0.12$\,ms at the 99th percentile) on all three datasets (Table~\ref{tab:pi}, Figure~\ref{fig:edge}). This is $1.4\times$ the cost of the same network without the radius and $2.9$ to $3.0\times$ that of an uncertified ReLU network of the same size. The orthonormal GroupSort network is itself slower than a ReLU one in this implementation. A smoothing vote costs $2.2$\,ms with $100$ passes and $22$\,ms with $1000$, which is $17$ to $20$ and $164$ to $198$ times a certified decision. Throughput at batch $32$ is $41{,}562$ to $50{,}618$ certified decisions per second. A $20$\,s sustained run keeps $40{,}396$ to $49{,}009$ per second without throttling at a maximum SoC temperature of $59.3\,^{\circ}$C. Model files are $70$ to $88$\,KB (about half in float16) and the process uses $34$ to $38$\,MB. One adaptation round on $256$ labeled flows takes $4.5$ to $5.7$\,ms, of which over $90\%$ is the body forward pass. The head update takes under $0.5$\,ms and recertification about $0.03$\,ms, so the certificate adds a negligible cost to adaptation. Energy per decision is of the order of a few microjoules, but the PMIC readings are coarse and we use only latency ratios. These are numpy timings on one board.

\begin{table}[!t]
\centering
\caption{Deployment on a Raspberry Pi~5}
\label{tab:pi}
\scriptsize
\setlength{\tabcolsep}{2.4pt}
\resizebox{\columnwidth}{!}{\begin{tabular}{@{}l r r r@{}}
\toprule
 & CIC & UNSW & Edge \\
\midrule
Parameters & 23,375 & 18,474 & 23,470 \\
Model file (KB) / float16 (KB) & 88 / 46 & 70 / 36 & 88 / 46 \\
Process memory (MB) & 34 & 37 & 38 \\
\midrule
\multicolumn{4}{@{}l}{\textit{Median latency per flow (ms)}}\\
Plain prediction & 0.079 & 0.075 & 0.080 \\
Prediction + certified radius (ours) & \textbf{0.112} & \textbf{0.106} & \textbf{0.112} \\
\quad 99th percentile & 0.121 & 0.114 & 0.119 \\
Smoothing vote, 100 passes & 2.24 & 1.78 & 2.25 \\
Smoothing vote, 1000 passes & 22.1 & 17.4 & 22.2 \\
PGD-AT (ReLU, no certificate) & 0.039 & 0.035 & 0.039 \\
\midrule
\multicolumn{4}{@{}l}{\textit{Certified decisions per second}}\\
Batch 1 / batch 32 & 8,950 / 41,732 & 9,390 / 50,618 & 8,966 / 41,562 \\
Sustained, 20\,s at batch 32 & 40,700 & 49,009 & 40,396 \\
\midrule
\multicolumn{4}{@{}l}{\textit{One adaptation round, 256 flows (ms)}}\\
Body features / head update / recertification & 5.16 / 0.48 / 0.027 & 4.13 / 0.35 / 0.020 & 5.19 / 0.45 / 0.025 \\
Complete round & 5.67 & 4.50 & 5.66 \\
Max.\ SoC temperature ($^{\circ}$C) & 58.2 & 59.3 & 58.7 \\
\bottomrule
\end{tabular}
}
\par\vspace{3pt}
\parbox{\columnwidth}{\scriptsize\raggedright \textit{Note:} numpy, float32, seed-0 final model, 4 threads; the 1-thread run gives the same latencies within 1\%; $2.4$\,GHz, no throttling. Smoothing rows time one vote without the confidence-bound step, so they are lower bounds on a full certificate.}
\end{table}

% =====================================================================
\section{Discussion}\label{sec:disc}
The results support a narrower claim than ``certified and adaptive intrusion detection'' might suggest. A network of orthonormal hidden layers with a margin term certifies most flows of three benchmarks at $\varepsilon=2$ with one forward pass, and no audit produced a counterexample. Soundness is guaranteed by Theorem~\ref{thm:cert}, so the audit is a check on the implementation. It is valuable because it uses strong attacks and adapted heads. It cannot show tightness, and on two of three datasets even the positive control is uninformative.

The cost-weighted threat model, not the network, carries most of the gain. The same orthonormal body with every feature free certifies $0.516$, $0.790$ and $0.596$ at $\varepsilon=2$, with an F1 that is $0.09$ to $0.21$ below O1. Once the destination port is out of the adversary's reach and the other protected features are expensive, the Lipschitz constant in the radius reflects only the coordinates that can actually move. Lipschitz certificates are therefore not strong for intrusion detection in general; they become useful when the threat model is as narrow as the attacker's real constraints. This also makes the threat model the load-bearing assumption. Judged with all features free, the $\rho=4$ model has attacked accuracy of $0.035$, $0.000$ and $0.032$ at $\varepsilon=2$. The all-free model, in contrast, gives up certified accuracy and F1 for robustness the operator may not need. The parameter $\rho$ interpolates between the two, and our coarse sweep does not select it. An operator has to defend a mapping from features to costs. A feature is hard-protected if changing it changes the traffic's function or is enforced elsewhere. A feature is expensive if the attacker must alter the traffic generator or add packets, which is the realizability question of problem-space attacks \cite{pierazzi2020}. We take the partition as given.

The certificate is competitive at small budgets and not at large ones for two measured reasons. The looseness of a Lipschitz radius, factorized in Proposition~\ref{prop:exact}, shows up as a median ratio of $1.1$ to $2.2$ between empirical and certified radii. This matters at budgets where radii cluster below the budget. The distribution of radii itself is also concentrated. On Edge-IIoTset, certified accuracy falls from $0.952$ to $0.001$ between $\varepsilon=2$ and $4$, while attacked accuracy is $0.727$. Smoothing is not limited by a worst-case constant and keeps certifying where the Lipschitz bound is vacuous. This suggests a division of labor that the data support but do not prove. A deterministic one-pass certificate fits when the operating point is at or below the trained scale. Smoothing fits when a large certified budget is required. Raising the training margin to $2$ narrows the gap ($+24.7$ and $+27.4$ points at $\varepsilon=4$) at a cost in F1. A combination of smoothing and the margin machinery is untested.

Certification and adaptation pull in different directions. The radius depends on both the margins $g_j$ and the head distances $D_{yj}$, and adaptation changes both; under plain cross-entropy the radius moves the wrong way. A plausible reading is that the head separates the new families by increasing $D_{yj}$ faster than the margins grow. This is consistent with Proposition~\ref{prop:stab} and the recovery under the margin-aware loss. However, we did not measure the two separately, so it is a hypothesis. The practical consequence is that the update has to be told what to protect. The margin term is a dial and not a fix: it is cheap on CIC-IDS2017, moderately costly on Edge-IIoTset, and disables adaptation on UNSW-NB15 at its largest setting. The regret analysis plays a smaller role than its notation suggests. The bounds hold in all twelve cases but are loose by factors of $30$ to $80{,}000$. They justify $R_\Theta$ and the step size and explain why the head cannot diverge, but not the size of the benefit. One conservative policy that we do \emph{not} evaluate is to accept a head update only if its recertification on a reference window does not reduce certified accuracy by more than a tolerance. Recertification costs $0.03$\,ms, so the check is cheap.

For deployment, a certified decision at $0.11$\,ms and an adaptation round at under $6$\,ms make the method cheap enough for a gateway handling tens of thousands of flows per second. The certificate comes as a by-product. The radius could serve as a confidence signal for triage or as a drift monitor on unlabeled traffic; neither is evaluated. A shift that the frozen body encodes poorly is not repaired by the head, as on Edge-IIoTset.

The limitations are as follows. The certificate concerns feature-space perturbations of a single flow inside a budget set whose partition and costs are assumptions. It does not cover multi-flow, timing, or packet-level attacks beyond the mobility the partition allows, poisoning, or label manipulation. Our attacks are a lower bound on the white-box worst case. The data split is fixed, and ablations use two seeds on two datasets. Adaptation uses two novel families per dataset and one shift. The Pi measurements use one board, and the margin target $2$ was explored after the final configuration was fixed. The datasets are laboratory benchmarks. The smoothing baseline provides a probabilistic guarantee, and we compare it with a deterministic one on certified accuracy alone. The smoothing study samples $\sigma\in\{1,2\}$, two confidence levels, and up to $2100$ passes but does not exhaust the trade-offs. Baselines were trained for fewer epochs than O1. The one-pass model's F1 is $1$ to $4$ points below PGD-AT(2) and $2$ to $7$ below TRADES. Its attacked accuracy at $\varepsilon=4$ is at or below that of PGD-AT(4). We did not compare against other Lipschitz certified-training methods \cite{tsuzuku2018,anil2019,li2019,leino2021}. Four directions follow. The first is to tie the budget set to packet-level manipulations, so that $\rho$ and the hard-protected set are derived rather than assumed. The second is to tighten the certificate using Proposition~\ref{prop:exact} or by combining it with smoothing. The third is to make adaptation certificate-preserving by construction. The fourth is to evaluate the unlabeled use of the radius.

% =====================================================================
\section{Conclusion}\label{sec:conclusion}
We studied whether a flow-level intrusion detector can carry a certificate with three properties. The certificate should be cheap enough for an edge device, honest about what an attacker can change, and able to adapt to new attack families without retraining. The design combines three parts. The first is an orthonormal GroupSort body trained with a margin term and a short adversarial branch. The second is a certificate in a cost-weighted budget set that treats the destination port as unmovable and soft-protected features as expensive. The third is head-only adaptation whose certificate is recomputed in closed form. We proved that the certificate is sound and monotone in the cost, quantified its looseness, bounded the certified training error, and gave regret and stability bounds for the head updates.

On CIC-IDS2017, UNSW-NB15 and Edge-IIoTset the certificate is sound in every audit and usable at moderate budgets. It certifies $0.873$, $0.954$ and $0.952$ of the flows at $\varepsilon=2$ in a $0.11$\,ms forward pass on a Raspberry Pi~5. This is within $0$ to $3.7$ points of randomized smoothing at that budget. The cost-weighted threat model raises certified accuracy at $\varepsilon=2$ by $27$ to $41$ points over the all-features-free model, provided the protected features cannot be moved. Head-only adaptation recovers new families in milliseconds per window and is recertified without a violation, but it erodes the certificate unless told to protect it, and protection costs recall. The conclusions are limited. At $\varepsilon=4$ the certificate lags smoothing and the model's own empirical robustness. F1 is a few points below adversarial training. Adaptation on UNSW-NB15 does not recover both recall and certification. The regret bounds are loose by orders of magnitude. Within these limits, a deterministic one-pass certificate under a realistic cost-weighted threat model is a practical component of an intrusion detector. The price of adapting such a detector can be measured and controlled. The open problems are grounding the budget set in packet-level manipulations and designing adaptation that preserves the certificate by construction.

\section*{Acknowledgment}
This work was supported by the Connectivity Innovation Network (CIN), Charles Sturt University, under Project ID 104144. The authors thank CIN for its financial support and their colleagues at Charles Sturt University for their contributions to this study. Besides, the authors used LLMs solely to improve the manuscript's language and clarity; they take full responsibility for all original research content.

\balance
\bibliographystyle{IEEEtran}
\bibliography{references}
\end{document}